\documentclass[aps,prd,reprint,raggedbottom,superscriptaddress,nofootinbib,amsmath,amssymb]{revtex4-2}
\usepackage{tikz}
\newlength{\atlasexampleswidth}
\newcommand{\atlasdash}{\noalign{\vskip 1.5pt\hbox to \linewidth{\color{black!32}\xleaders\hbox{\rule{2.8pt}{.45pt}\kern 2pt}\hfill}\vskip 1.5pt}}
\usepackage[hidelinks]{hyperref}
\usepackage{orcidlink}
\hypersetup{pdftitle={Quantum Energy Cancellation by Horizons},
            pdfauthor={Michael R. R. Good and Eric V. Linder}}
\DeclareMathOperator{\sech}{sech}
\newcommand{\dd}{\mathrm{d}}
\newenvironment{points}
  {\begin{itemize}\setlength{\itemsep}{2pt}\setlength{\parskip}{0pt}}
  {\end{itemize}}

\begin{document}
\title{Quantum Energy Cancellation between Horizons}
\author{Michael R.\,R. Good\,\texorpdfstring{\orcidlink{0000-0002-0460-1941}}{}}
\email{muon@asu.edu}
\affiliation{Physics Department \& Energetic Cosmos Laboratory, Nazarbayev University, Astana 010000, Qazaqstan}
\affiliation{Leung Center for Cosmology \& Particle Astrophysics, National Taiwan University, Taipei 10617, Taiwan}
\affiliation{Beyond Center for Fundamental Concepts in Science, Arizona State University, Tempe, AZ 85287, USA}
\author{Eric V. Linder\,\texorpdfstring{\orcidlink{0000-0001-5536-9241}}{}}
\email{evlinder@lbl.gov}
\affiliation{Berkeley Center for Cosmological Physics \& Berkeley Lab, University of California, Berkeley, CA 94720, USA}

\begin{abstract}
Between two horizons, positive and negative quantum energy can cancel in each direction, leaving zero net radiated energy. 
Using the accelerated boundary correspondence we derive the trajectory of the analogous accelerated mirror. We further give a classification of one- and two-horizon spacetimes, showing black hole equivalents where known, and discuss connections to cosmic genesis, where the universe is a temporary quantum fluctuation with no net energy. 
\end{abstract}
\maketitle
% Keep the outline compact in the two-column PRD layout.
\begingroup
\makeatletter
\def\l@f@section{\addvspace{3pt}}
\makeatother
%\tableofcontents
\endgroup

\section{Introduction} 

Quantum fields can carry negative energy flux, and in unitary moving-mirror models of complete evaporation, an interval of it is unavoidable~\cite{wilczekus}. How much of the positive energy emitted during the motion can a negative pulse cancel? For a classical point charge, the radiated power is proportional to the square of the proper acceleration \(\alpha\). The same square appears for a perfectly reflecting mirror in the vacuum of a massless scalar field. If the mirror is asymptotically inertial, with its velocity approaching a subluminal limit at each end of its trajectory, the Larmor formula gives the total energy radiated to both sides, \(E_R+E_L=(6\pi)^{-1}\int_{-\infty}^{\infty}\alpha^2\,\dd t\)~\cite{QuantumPower}. This energy is strictly positive whenever the mirror accelerates.

Two loopholes in this argument arise from the presence 
of third derivatives, $\dot\alpha$, and of horizons. Moving mirrors provide a simple laboratory for studying quantum radiation in a \(1+1\)-dimensional spacetime~\cite{Moore1970,DeWitt1975,Fulling76,DaviesFulling,FordVilenkin1982,WalkerDavies1982,Neto2026}. The trajectory of the mirror determines the radiation to each side through \(\dot\alpha\), the rate of change of the proper acceleration with lab time. Integrating by parts gives the positive square above together with a boundary term. That term vanishes for asymptotically inertial, subluminal motion. Horizons can bound the sets of rays reflected by the mirror just as a black-hole horizon limits which rays escape to infinity. When the interval of retarded or advanced time has a finite endpoint, the boundary term there need not vanish.

For an eternally uniformly accelerated mirror, \(\dot\alpha=0\) and the mean energy flux vanishes on every reflected ray~\cite{Fulling76,Rindler}. Suppose now that the proper acceleration departs smoothly from its constant value and then returns to it. The mirror emits flux of both signs during this excursion.
We investigate whether the epochs of negative energy flux can exactly cancel those of positive energy flux, see ~\cite[App.~B]{GoodLinder}, and so leave zero net energy on each side separately. The right and left fluxes carry different Doppler factors, so balancing the pulses on one side does not guarantee balance on the other.

We find a smooth trajectory for which the positive and negative pulses carry equal and opposite energies on each side of the mirror. Of the 21 horizon endpoint classes for mirrors defined at all lab times, only the class containing uniform acceleration endpoints permits this cancellation with absolutely integrable flux on both sides. The mirror approaches light speed in opposite directions at its past and future horizons, with a finite, nonzero limiting proper acceleration at each. For a fixed pulse shape and fixed limiting accelerations in our family, exactly one nonzero amplitude gives \(E_R=E_L=0\).

Section~\ref{sec:cancel} presents a simple example where this holds, and identifies key properties of the trajectory. Section~\ref{sec:whytwo} considers the role of horizons, and Section~\ref{sec:classes} categorizes classes of horizons by their endpoint behaviors. 
We explore the extension to cosmologies in Section~\ref{sec:cosmological-correspondence}, and conclude in Section~\ref{sec:concl}.

% For t >= 0, gap(t) is the integral of 1+w/sqrt(1+w^2) from t to infinity.
% Setting x(t)=-t-gap(t) places the future horizon at v=0; x(-t)=x(t).
\def\profiledata{%
  0.000/2.6037973, 0.125/2.4749251,%
  0.250/2.3387061, 0.375/2.1962545,%
  0.500/2.0492096, 0.625/1.8995179,%
  0.750/1.7492611, 0.875/1.6005473,%
  1.000/1.4554477, 1.125/1.3159461,%
  1.250/1.1838740, 1.375/1.0608180,%
  1.500/0.9480060, 1.625/0.8462019,%
  1.750/0.7556464, 1.875/0.6760731,%
  2.000/0.6067995, 2.125/0.5468653,%
  2.250/0.4951760, 2.375/0.4506225,%
  2.500/0.4121608, 2.625/0.3788563,%
  2.750/0.3498989, 2.875/0.3246016,%
  3.000/0.3023894, 3.125/0.2827846,%
  3.250/0.2653916, 3.375/0.2498835,%
  3.500/0.2359890, 3.625/0.2234830,%
  3.750/0.2121776, 3.875/0.2019157,%
  4.000/0.1925649, 4.125/0.1840135,%
  4.250/0.1761665, 4.375/0.1689430,%
  4.500/0.1622735, 4.625/0.1560983,%
  4.750/0.1503656, 4.875/0.1450305,%
  5.000/0.1400539, 5.250/0.1310431,%
  5.500/0.1231054, 6.000/0.1097722,%
  7.000/0.0901699, 8.000/0.0764732,%
  10.000/0.0586214, 14.000/0.0399362,%
  20.000/0.0270073, 32.000/0.0163890,%
  64.000/0.0079995, 128.000/0.0039525}
\begin{figure*}[t]
\centering
\definecolor{mirrorBlue}{HTML}{153E66}
\tikzset{
  worldline/.style={mirrorBlue,line width=1.55pt},
  horizon/.style={black!85,densely dotted,line width=.80pt},
  time grid/.style={draw=blue!15!gray!73,line width=.34pt},
  space grid/.style={draw=brown!20!gray!80,line width=.36pt,dash pattern=on 2pt off 1.4pt},
  axis/.style={black!72,thin,->},
}
% Construct both panels from the same null-coordinate data.
\def\cartpath{}\def\confpath{}
\foreach \s/\gap in \profiledata {
  \ifdim\s pt<4.51pt
    \pgfmathsetmacro{\pos}{-\s-\gap}
    \xdef\cartpath{\cartpath (\pos,\s)}
  \fi
  \pgfmathsetmacro{\uangle}{atan((2*\s+\gap)/3)}
  \pgfmathsetmacro{\vangle}{-atan(\gap/3)}
  \pgfmathsetmacro{\xx}{(\vangle-\uangle)/180}
  \pgfmathsetmacro{\tt}{(\vangle+\uangle)/180}
  \xdef\confpath{\confpath (\xx,\tt)}
}
\begin{minipage}[t]{.46\linewidth}\centering
\textbf{(a)} Cartesian spacetime\par\smallskip
\begin{tikzpicture}[x=.81cm,y=.81cm,font=\footnotesize]
  \path[use as bounding box] (-5.75,-4.65) rectangle (1.25,4.65);
  \foreach \tick in {-4,-2,0,2,4}{
    \draw[black!11] (-5,\tick)--(.55,\tick);}
  \foreach \tick in {-5,-3,-1}{
    \draw[black!11] (\tick,-4.25)--(\tick,4.25);}
  \draw[axis] (-5.15,0)--(.8,0) node[right] {\(x\)};
  \draw[axis] (0,-4.25)--(0,4.42) node[above] {\(t\)};
  \foreach \tick in {-5,-3,-1}{
    \draw[black!55] (\tick,-.08)--(\tick,.08);
    \node[below=2pt,fill=white,inner sep=.6pt] at (\tick,0) {\(\tick\)};}
  \foreach \tick in {-4,-2,2,4}{
    \draw[black!55] (-.08,\tick)--(.08,\tick);
    \node[right=2pt] at (0,\tick) {\(\tick\)};}
  \draw[horizon] (-4.25,4.25)--(0,0)--(-4.25,-4.25);
  \node[fill=white,inner sep=1pt] at (-2.40,3.05) {\(v=0\)};
  \node[fill=white,inner sep=1pt] at (-2.40,-3.05) {\(u=0\)};
  \begin{scope}
    \clip (-5,-4.25) rectangle (.55,4.25);
    \foreach \sign in {1,-1}{\begin{scope}[yscale=\sign]
      \draw[worldline] plot coordinates {\cartpath};

    \end{scope}}
  \end{scope}
\end{tikzpicture}
\end{minipage}\hfill
\begin{minipage}[t]{.50\linewidth}\centering
\textbf{(b)} Conformal spacetime\par\smallskip
\begin{tikzpicture}[x=3.10cm,y=3.10cm,font=\footnotesize]
  \path[use as bounding box] (-1.30,-1.212) rectangle (1.30,1.212);
% Under U=atan(u/3), V=atan(v/3), a fixed t=k has
  % T=[atan(k/3)+asin(sin(atan(k/3))*cos(pi*X))]/pi.
  % Interchanging X and T gives x=k. PGF measures angles in degrees.
  \foreach \k in {-6,-3,-1,1,3,6}{
    \pgfmathsetmacro{\anglek}{atan(\k/3)}
    \draw[time grid] plot[domain=-1:1,samples=55,variable=\q]
      (\q,{(\anglek+asin(sin(\anglek)*cos(180*\q)))/180});
    \draw[space grid] plot[domain=-1:1,samples=55,variable=\q]
      ({(\anglek+asin(sin(\anglek)*cos(180*\q)))/180},\q);
  }
  \draw[black!78,line width=.65pt] (0,-1)--(1,0)--(0,1)--(-1,0)--cycle;
  \draw[axis,black!60] (-.88,0)--(.83,0) node[above,black] {\(X\)};
  \draw[axis,black!60] (0,-.86)--(0,.84) node[right,black] {\(T\)};
  \draw[horizon] (-.5,.5)--(0,0)--(-.5,-.5);
  \foreach \sign in {1,-1}{\begin{scope}[yscale=\sign]
    \draw[worldline] plot coordinates {\confpath (-.5,.5)};

  \end{scope}}
  \foreach \sign in {-1,1}{\fill (-.5,\sign*.5) circle (.9pt);}
  \node[above] at (0,1) {\(i^+\)};
  \node[below] at (0,-1) {\(i^-\)};
  \node[left] at (-1,0) {\(i^0_L\)};
  \node[right] at (1,0) {\(i^0_R\)};
  \node[above left=0pt] at (-.5,.5) {\(\mathcal{I}_L^+\)};
  \node[below left=0pt] at (-.5,-.5) {\(\mathcal{I}_L^-\)};
  \node[above right=0pt] at (.5,.5) {\(\mathcal{I}_R^+\)};
  \node[below right=0pt] at (.5,-.5) {\(\mathcal{I}_R^-\)};
\end{tikzpicture}
\end{minipage}\par\smallskip
\caption{The mirror of Eq.~\eqref{eq:tanh} (blue) approaches the past horizon \(u=0\) and the future horizon \(v=0\) (dotted). In the conformal diagram, solid grid curves mark constant \(t\) and dashed curves mark constant \(x\), at \(\pm1,\pm3,\pm6\).}
\label{fig:worldlines}
\end{figure*}
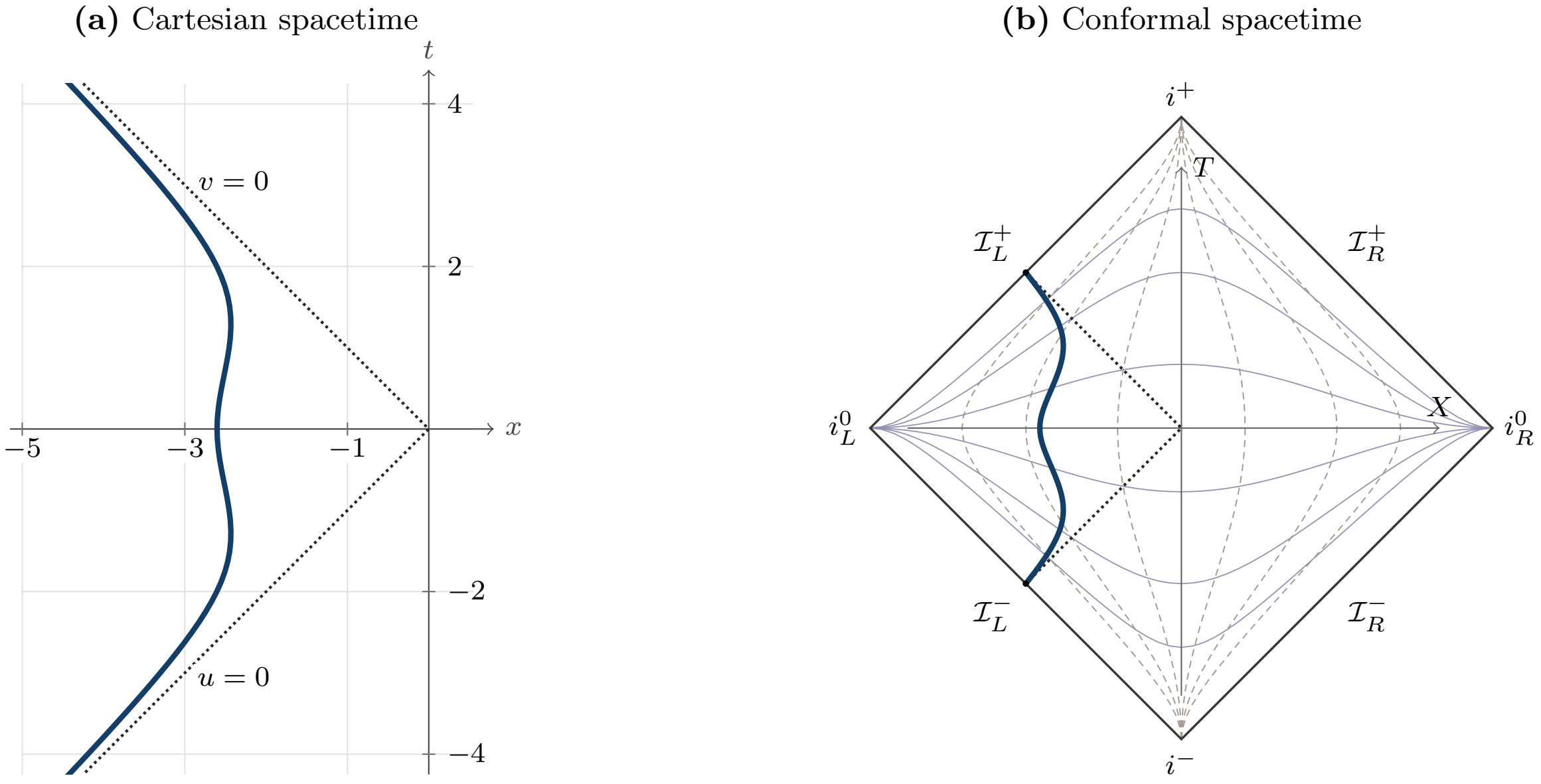

%%%%%%%%%%%%%%%%%%%%% 
\section{Energy cancellation} \label{sec:cancel} 

We consider a perfect mirror in the Minkowski in-vacuum of a massless scalar field in \(1+1\) dimensions. We set \(\hbar=c=1\) and use a unit time scale. {Each side of the mirror has an emitted energy that is the integral of the signed flux over the rays reflected to that side.}

\subsection{A simple mirror}
Choose the celerity \(w=\gamma\dot x\) and signed proper acceleration \(\alpha=\dot w\) to be
\begin{equation}
 w(t)=\tfrac32\tanh t-t,\qquad
 \alpha(t)=\tfrac32\sech^2 t-1 .
 \label{eq:tanh}
\end{equation}
Dots denote lab-time derivatives and \(\gamma=\sqrt{1+w^2}\). The mirror approaches light speed to the right (positive sign) in the past and to the left (negative sign) in the future. 
Spacetime and conformal (Penrose) diagrams are shown in Figure~\ref{fig:worldlines}. 

The reflected powers per unit lab time are
\begin{equation}
 12\pi P_R=-(\gamma+w)\dot\alpha,\qquad
 12\pi P_L=(\gamma-w)\dot\alpha .
 \label{eq:powers}
\end{equation}
On the right, \(\dot\alpha=-3\sech^2 t\,\tanh t\) gives a negative pulse followed by a positive one. Since \(w\) is odd, \(P_L(t)=P_R(-t)\), so the energies \(E_i=\int_{-\infty}^{\infty}P_i\,\dd t\) are equal.

Adding the powers to get the total from both sides eliminates \(\gamma\). {In Larmor form, \(6\pi(P_R+P_L)=\alpha^2-\dd(w\alpha)/\dd t\). Here \(w\alpha\sim t\) does not vanish, at both ends, so the boundary term must be retained in the energy integral.} Write \(\dot\alpha=\dd(\alpha+1)/\dd t\). Since \(w(\alpha+1)\to0\) at both ends, integration by parts gives
\begin{equation}
 12\pi E_R=12\pi E_L
 =-\int w\dot\alpha\,\dd t
 =\int\alpha(\alpha+1)\,\dd t .
 \label{eq:balance}
\end{equation}
Set \(y=\tanh t\). Then \(\alpha=(1-3y^2)/2\) and \((\alpha+1)\,\dd t=\tfrac32\,\dd y\), and the energy reduces to
\begin{equation}
 12\pi E_R=12\pi E_L
 =\tfrac34\bigl[y-y^3\bigr]_{-1}^{1}=0 .
 \label{eq:zero}
\end{equation} 

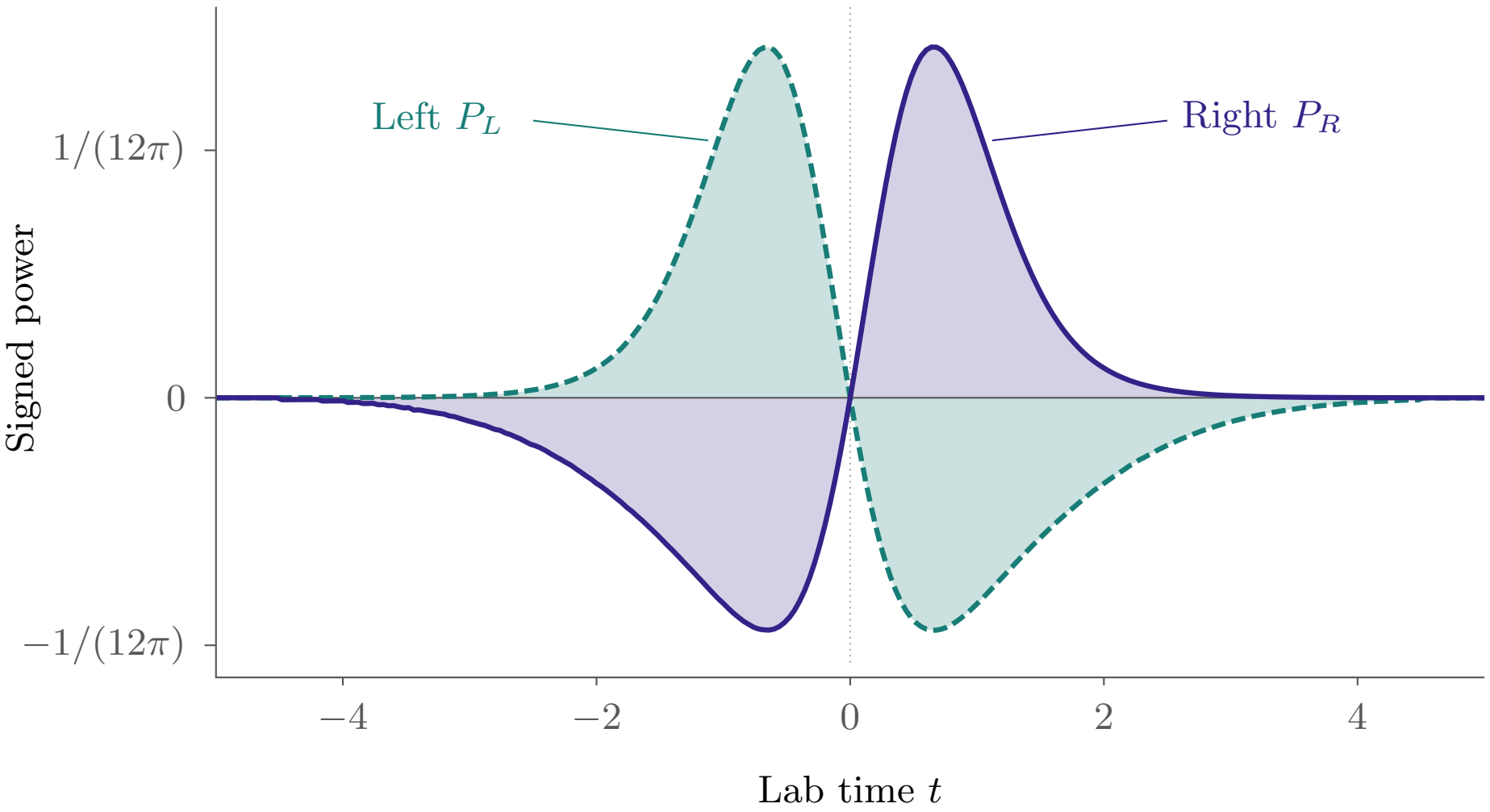
\begin{figure*}[!ht]
\centering
\definecolor{leftInk}{HTML}{187D76}
\definecolor{rightInk}{HTML}{332288}
\tikzset{left power/.style={leftInk,line width=1.2pt,dash pattern=on 3.3pt off 1.5pt},
         right power/.style={rightInk,line width=1.2pt},
         plot axis/.style={black!66,line width=.4pt}}
\begin{tikzpicture}[x=1.04cm,y=2.03cm,font=\small]
  \path[use as bounding box] (-6.56,-1.68) rectangle (5.25,1.68);
  % Compute the signed powers of Eq. (2) on a common lab-time grid.
  % Drawing coordinates are 12 pi times P; tick labels give physical power.
  \def\leftPath{}\def\rightPath{}
  \foreach \i in {-125,...,125}{
    \pgfmathsetmacro{\t}{\i/25}
    \pgfmathsetmacro{\h}{exp(-2*abs(\t))}
    \pgfmathsetmacro{\z}{sign(\t)*(1-\h)/(1+\h)}
    \pgfmathsetmacro{\celerity}{1.5*\z-\t}
    \pgfmathsetmacro{\gval}{sqrt(1+\celerity*\celerity)}
    \pgfmathsetmacro{\adot}{-12*\z*\h/((1+\h)*(1+\h))}
    \pgfmathsetmacro{\PL}{(\gval-\celerity)*\adot}
    \pgfmathsetmacro{\PR}{-(\gval+\celerity)*\adot}
    \xdef\leftPath{\leftPath (\t,\PL)}
    \xdef\rightPath{\rightPath (\t,\PR)}
  }
  \fill[leftInk!23] (-5,0)--plot coordinates {\leftPath}--(5,0)--cycle;
  \fill[rightInk!21] (-5,0)--plot coordinates {\rightPath}--(5,0)--cycle;
  \draw[black!33,densely dotted] (0,-1.07)--(0,1.58);
  \draw[plot axis] (-5,0)--(5,0);
  \draw[left power] plot coordinates {\leftPath};
  \draw[right power] plot coordinates {\rightPath};
  \draw[plot axis] (-5,1.58)--(-5,-1.13)--(5,-1.13);
  \foreach \t in {-4,-2,0,2,4}{
    \draw[plot axis] (\t,-1.13)--++(0,-.032) node[below=1pt] {\(\t\)};}
  \foreach \y/\tick in {-1/{-1/(12\pi)},0/0,1/{1/(12\pi)}}{
    \draw[plot axis] (-5,\y)--++(-.09,0) node[left=1pt] {\(\tick\)};}
  \node[rotate=90] at (-6.52,.24) {Signed power};
  \node at (0,-1.58) {Lab time \(t\)};
  \node[text=leftInk] at (-3.25,1.13) {Left \(P_L\)};
  \draw[leftInk,thin] (-2.50,1.12)--(-1.12,1.04);
  \node[text=rightInk] at (3.25,1.13) {Right \(P_R\)};
  \draw[rightInk,thin] (2.50,1.12)--(1.12,1.04);
\end{tikzpicture}
\caption{Signed power radiated for the mirror with celerity \(w(t)=\tfrac32\tanh t-t\) of Eq.~\eqref{eq:tanh}. The left-moving power (dashed teal) and right-moving power (solid indigo) obey \(P_L(t)=P_R(-t)\) by Eq.~\eqref{eq:powers}. The positive pulse occurs before the negative pulse for left-moving power and after for right-moving power. For each curve, the full areas above and below zero are equal, giving \(E_L=E_R=0\) [Eq.~\eqref{eq:zero}].}
\label{fig:pulse-powers}
\end{figure*}

Figure~\ref{fig:pulse-powers} shows the signed powers \(P_L(t)\) and \(P_R(t)\) on the same time axis. Note that the integral of each individually (the energy of each side) and of their sum (total energy) is zero. 
The mirror demonstrates a perfect energy cancellation.

%%%%%%%%%%%%%%%%

%%%%%%%%%%%%%%%
\subsection{The general cancellation condition}

We can generalize this example.  
For a general pulse, the cancellation amplitude follows from two assumptions.
\begin{points}
 \item \(\alpha(t)=-C+Ah(t)\), with \(C>0\) and \(w(0)=0\). 

 Here \(C>0\) gives \(w\sim-Ct\), producing past right-moving and future left-moving horizons. 
 \item A smooth, even, nonnegative pulse \(h\not\equiv0\), with \(h=O(|t|^{-1-\epsilon})\) and \(\dot h=O(|t|^{-2-\epsilon})\) for some (not necessarily small) \(\epsilon>0\).
\end{points}
Since \(h\) is even and \(w(0)=0\), \(w(t)=\int_0^t\alpha(s)\,\dd s\) is odd. Thus \(P_L(t)=P_R(-t)\) and \(E_R=E_L\). Since \(w(\alpha+C)\to0\) at both ends, the same integration by parts gives
\begin{equation}
 12\pi E_R=\int\alpha(\alpha+C)\,\dd t
 =A\int (Ah-C)h\,\dd t .
 \label{eq:general}
\end{equation}
The energy from each side, as well as their sum, will be 
zero when 
\begin{equation}
 \boxed{\displaystyle A_\star=C\,\frac{\int h\,\dd t}{\int h^2\,\dd t}} .
 \label{eq:tuning}
\end{equation}
For \(C=1\) and \(h=\sech^2 t\), the ratio is \(2/(4/3)=3/2\), 
i.e.\ the example of the previous subsection. 
{More generally, for \(h(t)=\sech^{2m}t\) with \(m>0\), 
so that indeed $h$ is even and goes to zero appropriately asymptotically, the substitution \(y=\tanh t\) gives \(\int h\,\dd t=B(\tfrac12,m)\). Hence
\begin{equation}
 \frac{A_\star}{C}=
 \frac{\Gamma(m)\,\Gamma(2m+\tfrac12)}
      {\Gamma(m+\tfrac12)\,\Gamma(2m)} .
 \label{eq:sech-family}
\end{equation}
For integer \(m\ge1\), this is \(\prod_{k=m}^{2m-1}\bigl(1+\tfrac{1}{2k}\bigr)\). 
This entire family will exhibit quantum energy cancellation.}

%%%%%%%%%%%%%%%%%% 
\section{Why two horizons are required} \label{sec:whytwo} 

We now show that a mirror whose trajectory extends over all lab times can emit nonzero flux with \(E_R=E_L=0\) only if it approaches a horizon in the past and another in the future. Let \(u=t-x\), \(v=t+x\), and \(D=(\dd v/\dd u)^{-1/2}\). The right flux satisfies \(12\pi F_R=D''/D\), where primes denote \(u\)-derivatives~\cite{Fulling76,DaviesFulling}. Thus
\begin{equation}
 12\pi\int_a^b F_R\,\dd u
 =\left[\frac{D'}{D}\right]_a^b
 +\int_a^b\left(\frac{D'}{D}\right)^2\dd u .
 \label{eq:horizons}
\end{equation}
On a complete outgoing null line, absolutely integrable flux gives a vanishing endpoint term. The square then gives positive energy for any nonzero flux. Cancellation on both sides therefore requires a finite endpoint in each null coordinate. The past and future horizons then have opposite limiting velocities.

Within this family, \(w\) is therefore odd. A boost generally removes this lab-time symmetry while preserving \(E_R=E_L=0\), so cancellation itself does not require oddness.

At a finite \(u\)-horizon, \(v\) diverges and \(D\to0\). Integrable \(F_R\) gives \(D\) a finite slope. A zero slope would force \(D\equiv0\) by uniqueness of \(D''=12\pi F_R D\). Hence \(D'=-\alpha\) approaches a finite nonzero value. The same argument at the other horizon gives a limiting acceleration of the same sign, possibly of different magnitude.

\onecolumngrid
\clearpage
\section{Horizon endpoint classes}
\label{sec:classes} 

Given the key role of horizons in quantum energy cancellation, we characterize the cases more formally. 
We classify smooth timelike mirrors with limiting velocities at both ends of lab time. A horizon is a finite limit of \(u=t-x\) or \(v=t+x\). Its limiting \(|\alpha|\) is infinite (\(H_\infty\)), finite and nonzero (\(H_a\)), or zero (\(H_0\)). Two \(H_a\) limits may differ. A horizonless end is subluminal (\(\mathsf I\)) or approaches light speed with both null coordinates unbounded (\(\mathsf C\)).

A single horizon can be reached from an asymptotic initial subluminal state \(\mathsf I\) or an asymptotic lightspeed state \(\mathsf C\). Each can reach any of $H_\infty$, $H_a$, or $H_0$. The subluminal state can always be boosted to initial velocity zero, without altering the global properties, and the lightspeed case can have the same, or opposite, asymptotic signs of velocity. Thus there are $3+2\times3=9$ single horizon cases. We ignore time reversal (which swaps the initial and final states and reverses both velocities), and spatial reflection (which swaps left and right, \(u\leftrightarrow v\)): neither affects the global properties.

For two horizons, with three possibilities each -- $H_\infty$, $H_a$, or $H_0$ -- there are $2\times6=12$ possibilities, where the 2 is from asymptotic velocities having the same or opposite signs (we choose all mirrors to end moving left), and again we ignore time reversal and spatial reflections. 

Table~\ref{tab:classes} compiles the 21 classes, with notes on correspondences to black hole, spacetime, and mirror cases. For unequal past-future types, the smaller limiting \(|\alpha|\) is put first. All mirrors end moving left at finite \(v_+\). 

Figure~\ref{fig:one-horizon} and Figure~\ref{fig:two-horizons} show the spacetime diagrams for the different one-horizon and two-horizon classes, respectively.

% Keep Table I on the same page as its definitions.
\par\vspace{-6pt}
\begingroup
\setlength{\intextsep}{2pt}
\begin{table}[!h]
\caption{Horizon classes and published examples, ordered from past to future. At each horizon we assume that \(|\alpha|\) has a finite or infinite limit. \(\mathrm{R},\mathrm{L},0\) denote light speed to the right, light speed to the left, and rest. \(-\infty\) marks an absent past horizon; \textit{none known} marks a class without a known example. 
Branches use the cited coordinates. HSY is Hotta, Shino, and Yoshimura. KRW is Kumar, Reyes, and Wintergerst (\(A>0\) in driven cases 01--03). Taub--NUT has flat transverse sections for \(\epsilon=0\).}
\label{tab:classes}
\centering
\begingroup
\small

\setlength{\tabcolsep}{3.2pt}
\setlength{\atlasexampleswidth}{\dimexpr\linewidth-23pt-55pt-37pt-42pt-10\tabcolsep-2\arrayrulewidth\relax}
\renewcommand{\arraystretch}{1.0}
\begin{tabular}{lcccp{\atlasexampleswidth}}
\hline\hline
\makebox[23pt][l]{Class} & \makebox[55pt]{Past \(\to\) future} & \makebox[37pt]{Velocities} & \makebox[42pt]{Horizons} & Trajectory Examples \\
\hline
\multicolumn{5}{l}{\textit{One horizon}} \\[1pt]
01 & \(\mathsf I\to H_\infty\) & \(0\ \to\ \mathrm{L}\) & \(-\infty\to v_+\) & {\raggedright Schwarzschild~\cite{Wilczek,Cong2019,Holo2021,Black,GoodReflections,Cong2020}. Reissner--Nordstr\"om~\cite{RN}, Kerr~\cite{Kerr}, Kerr--Newman (KN)~\cite{KN}, Taub--NUT (\(\epsilon=1\)) and KN--Taub--NUT~\cite{Taub}. CGHS (Arcx, exponential escaping)~\cite{Hotta,JuarezLouko,WanMokhtar,AkalPRL,Sato,Basak,Arcx,CGHS}, Logex~\cite{Logex}, self-reflecting mirror~\cite{Exptau,Self}, escaping \(B_+\)~\cite{Akal,Biswas} and chasing \(C_-\)~\cite{Akal}, HSY (\(-1/2\leq\gamma<0\))~\cite{Hotta}, KRW orbit (iv) and driven \(1/2\le a<1\)~\cite{KRW}\par} \\
02 & \(\mathsf I\to H_a\) & \(0\ \to\ \mathrm{L}\) & \(-\infty\to v_+\) & {\raggedright Extremals (Reissner--Nordstr\"om~\cite{Extremal,ExtRN}, Kerr~\cite{Kerr}, Kerr--Newman~\cite{KN}, and KN--Taub--NUT~\cite{Taub}). Escaping \(B_0\)~\cite{Akal,Biswas} and chasing \(C_0\)~\cite{Akal}, HSY (\(\gamma=0\))~\cite{Hotta}, KRW orbit (i) and driven \(a=1\)~\cite{KRW}\par} \\
03 & \(\mathsf I\to H_0\) & \(0\ \to\ \mathrm{L}\) & \(-\infty\to v_+\) & {\raggedright Inertial horizons~\cite{GoodAbdikamalov2020}, escaping \(B_-\)~\cite{Akal,Biswas}, chasing \(C_+\)~\cite{Akal}, HSY (\(0<\gamma<1/2\))~\cite{Hotta}, KRW driven (\(a>1\))~\cite{KRW}\par} \\
\atlasdash
04 & \(\mathsf C\to H_\infty\) & \(\mathrm{L}\ \to\ \mathrm{L}\) & \(-\infty\to v_+\) & {\raggedright Taub--NUT (\(\epsilon=0\))~\cite{Taub}\par} \\
05 & \(\mathsf C\to H_a\) & \(\mathrm{L}\ \to\ \mathrm{L}\) & \(-\infty\to v_+\) & \multicolumn{1}{l}{\textit{none known}} \\
06 & \(\mathsf C\to H_0\) & \(\mathrm{L}\ \to\ \mathrm{L}\) & \(-\infty\to v_+\) & \multicolumn{1}{l}{\textit{none known}} \\
\atlasdash
07 & \(\mathsf C\to H_\infty\) & \(\mathrm{R}\ \to\ \mathrm{L}\) & \(-\infty\to v_+\) & {\raggedright Carlitz--Willey~\cite{CW} (studies~\cite{Nikishov,Channels,Cong2019,Biswas,Arcx,ThermalLarmor}, evaporation sequel~\cite{CWLife}), its inversion~\cite{GoodLinder}, dual-temperature mirror~\cite{Dual}, two-temperature interpolation~\cite{Verge}\par} \\
08 & \(\mathsf C\to H_a\) & \(\mathrm{R}\ \to\ \mathrm{L}\) & \(-\infty\to v_+\) & {\raggedright Schwarzschild--M\"obius (one horizon)~\cite{GoodLinder}, KRW pole branch [Eq.~(55)]~\cite{KRW}\par} \\
\noalign{\vskip 2pt}
09 & \(\mathsf C\to H_0\) & \(\mathrm{R}\ \to\ \mathrm{L}\) & \(-\infty\to v_+\) & \multicolumn{1}{l}{\textit{none known}} \\
\noalign{\vskip 3pt}
\noalign{\vskip 2pt}\hline
\multicolumn{5}{l}{\textit{Two horizons}} \\[1pt]
10 & \(H_\infty\to H_\infty\) & \(\mathrm{L}\ \to\ \mathrm{L}\) & \(v_-\to v_+\) & {\raggedright de Sitter~\cite{DS} (Reyes's unspliced \(\tanh\) map~\cite{Reyes}), Schwarzschild--de Sitter~\cite{SdS} (two-logarithm~\cite{Verge}, curved interior~\cite{Curved}), luminal squared-tanh mirror~\cite{LS}\par} \\
11 & \(H_\infty\to H_\infty\) & \(\mathrm{R}\ \to\ \mathrm{L}\) & \(u_-\to v_+\) & {\raggedright Davies--Fulling~\cite{DaviesFulling}, Birrell and Davies~\cite{BirrellDavies}, Hirata-Mukohyama-Takayanagi (HMT)~\cite{Hirata2008}, further studies~\cite{Slice,LS,Verge,DFglobal}\par} \\
12 & \(H_a\to H_\infty\) & \(\mathrm{L}\ \to\ \mathrm{L}\) & \(v_-\to v_+\) & {\raggedright Schwarzschild--M\"obius (two horizons)~\cite{GoodLinder}\par} \\
\noalign{\vskip 2pt}
13 & \(H_a\to H_\infty\) & \(\mathrm{R}\ \to\ \mathrm{L}\) & \(u_-\to v_+\) & {\raggedright KRW orbit (iii)~\cite{KRW}, Schwarzschild--M\"obius (\(u>-1\) branch)~\cite{GoodLinder}, transition between Carlitz--Willey and uniform acceleration~\cite{Verge}\par} \\
14 & \(H_0\to H_\infty\) & \(\mathrm{L}\ \to\ \mathrm{L}\) & \(v_-\to v_+\) & \multicolumn{1}{l}{\textit{none known}} \\
\noalign{\vskip 3pt}
15 & \(H_0\to H_\infty\) & \(\mathrm{R}\ \to\ \mathrm{L}\) & \(u_-\to v_+\) & {\raggedright KRW classical power-law mirror [Eq.~(33), \(A=0\), \(a=3/4\)]~\cite{KRW}\par} \\
\noalign{\vskip 2pt}
\atlasdash
16 & \(H_a\to H_a\) & \(\mathrm{L}\ \to\ \mathrm{L}\) & \(v_-\to v_+\) & {\raggedright Anti-de Sitter~\cite{DS}, Whittaker~\cite{Flipped}, even \(\mathrm{LS}^n\)~\cite{LS}\par} \\
\noalign{\vskip 2pt}
\hline
\multicolumn{1}{|l}{\textbf{17}\textsuperscript{\(\dagger\)}} & \(H_a\to H_a\) & \(\mathrm{R}\ \to\ \mathrm{L}\) & \(u_-\to v_+\) & \multicolumn{1}{p{\atlasexampleswidth}|}{{\raggedright \textbf{Quantum energy cancellation.} This work, Eq.~\eqref{eq:tanh}.\newline Only this class admits nonzero, absolutely integrable flux with \(E_R=E_L=0\).\par}} \\
\hline
18 & \(H_0\to H_a\) & \(\mathrm{L}\ \to\ \mathrm{L}\) & \(v_-\to v_+\) & \multicolumn{1}{l}{\textit{none known}} \\
\noalign{\vskip 3pt}
19 & \(H_0\to H_a\) & \(\mathrm{R}\ \to\ \mathrm{L}\) & \(u_-\to v_+\) &
{\raggedright Airy--M\"obius~\cite{GoodLinder,Verge}
(advanced-time inversion of the horizonless Light \& Airy mirror~\cite{Airy}),
KRW pole branch [Eqs.~(43)--(46)]~\cite{KRW}\par} \\
\atlasdash
20 & \(H_0\to H_0\) & \(\mathrm{L}\ \to\ \mathrm{L}\) & \(v_-\to v_+\) & \multicolumn{1}{l}{\textit{none known}} \\
21 & \(H_0\to H_0\) & \(\mathrm{R}\ \to\ \mathrm{L}\) & \(u_-\to v_+\) & \multicolumn{1}{l}{\textit{none known}} \\
\hline\hline
\end{tabular}\par\vspace{2pt}
\parbox{\linewidth}{\footnotesize\raggedright
\textsuperscript{\(\dagger\)}\,\textit{Other mirrors with these endpoints.}
Uniform acceleration (Rindler)~\cite{Fulling76,JaekelReynaud,Nikishov,Rindler,RindlerII,KRW,Biswas} has zero flux throughout.
Odd \(\mathrm{LS}^n\) (\(n\ge3\), e.g., cubed Rindler velocity)~\cite{LS}, Schwarzschild--M\"obius (\(u<-1\) branch)~\cite{GoodLinder}, and Whittaker (M\"obius branches)~\cite[App.~B]{Flipped} have nonzero net energy on at least one side.}
\endgroup
\end{table}
\clearpage
\endgroup
% All curves below are vector paths. No external figure files are required.
% In panels 01 and 07 use kappa=1 and v_H=1, with a common null-coordinate
% translation: p_01(u)=1-W_0(exp(-u)), p_07(u)=1-exp(-u).
% For the other illustrative representatives (except the exact panel 17), define
% f_r(s) = b_r sgn(r) [(1+exp(6(s-d_r)))^(r/6)-1].
% Set b_1=2, other b_r=1; d_{-1/3}=1, d_{-3}=-1/2, other d_r=0.
% For Q=u,v put Q(s) = f_{r_Q,future}(s) - f_{r_Q,past}(-s).
% At an endpoint moving to the right set (r_u,r_v)=(r,1),
% and at one moving to the left interchange u and v. For I use (1,1).
% The slow exponents are r=1/3 (C), -1/3 (H0), -1 (Ha), -3 (H infinity).
% All null derivatives are positive. |w| grows as |t|^((1-r)/2)
% on light-speed tails, so the three negative r's give the stated |alpha| limits.
% For unequal types place the smaller limiting proper-acceleration magnitude in the past.
% Reflect X (exchange u and v) when needed to make every future velocity negative.
% In panel 17 the actual Eq. (1) replaces the generic representative.
% The translation x -> x+1 relative to Fig. 1 puts the horizons at u=-1,v=1.
% The common compactification is U=atan(u), V=atan(v),
% (X,T)=(V-U,V+U)/pi. Sampled polylines include the analytic endpoints.
\definecolor{atlasink}{HTML}{174D70}
\tikzset{
 atlas boundary/.style={draw=black!60,line width=.48pt},
 atlas horizon/.style={draw=black!67,line width=.55pt,dash pattern=on 2pt off 1.45pt},
 atlas curve/.style={draw=atlasink,line width=1.25pt,line join=round,line cap=round},
 finite end/.style={circle,fill=atlasink,inner sep=0pt,minimum size=3.7pt},
 infinite end/.style={circle,draw=atlasink,fill=white,line width=.6pt,inner sep=0pt,minimum size=3.7pt},
 focus frame/.style={draw=black,line width=.9pt},
}
\def\atlasdiamond{\draw[atlas boundary] (0,-1)--(1,0)--(0,1)--(-1,0)--cycle;}
\newcommand{\atlaslabel}[3]{%
  \node[inner sep=0pt,font=\normalsize] at (0,-1.19) {\textbf{#1}\enspace\(#2\)};
  \node[inner sep=0pt,font=\footnotesize] at (0,-1.43) {#3};
}

\begin{figure}[!ht]
\centering
\begin{tikzpicture}[x=2.2cm,y=2.2cm]
\node[font=\large\bfseries] at (0,1.43) {One horizon};
\begin{scope}[shift={(-2.66,0.00)}]
\atlasdiamond
\draw[atlas horizon] (0.75000,-0.25000) -- (-0.25000,0.75000);
\draw[atlas curve] plot coordinates {
  (0.0000000,-1.0000000) (0.0004685,-0.9891148) (0.0017072,-0.9774594) (0.0036504,-0.9650996) (0.0062737,-0.9520597)
  (0.0095623,-0.9383544) (0.0135036,-0.9239964) (0.0180841,-0.9089992) (0.0232873,-0.8933794) (0.0290927,-0.8771573)
  (0.0354746,-0.8603588) (0.0424012,-0.8430154) (0.0498343,-0.8251657) (0.0577288,-0.8068545) (0.0660325,-0.7881341)
  (0.0746871,-0.7690629) (0.0836281,-0.7497052) (0.0927866,-0.7301301) (0.1020904,-0.7104096) (0.1114658,-0.6906175)
  (0.1208391,-0.6708275) (0.1301390,-0.6511110) (0.1392976,-0.6315358) (0.1482525,-0.6121642) (0.1569477,-0.5930523)
  (0.1653345,-0.5742488) (0.1733720,-0.5557946) (0.1810272,-0.5377228) (0.1882747,-0.5200586) (0.1950965,-0.5028201)
  (0.2014812,-0.4860188) (0.2074233,-0.4696600) (0.2129225,-0.4537442) (0.2179828,-0.4382672) (0.2226116,-0.4232217)
  (0.2268196,-0.4085971) (0.2306191,-0.3943809) (0.2340243,-0.3805590) (0.2370506,-0.3671160) (0.2397140,-0.3540360)
  (0.2420308,-0.3413025) (0.2440175,-0.3288991) (0.2456904,-0.3168096) (0.2470655,-0.3050178) (0.2481584,-0.2935083)
  (0.2489841,-0.2822659) (0.2495572,-0.2712761) (0.2498914,-0.2605253) (0.2500000,-0.2500000) (0.2498955,-0.2396879)
  (0.2495897,-0.2295769) (0.2490940,-0.2196560) (0.2484188,-0.2099145) (0.2475742,-0.2003424) (0.2465696,-0.1909304)
  (0.2454139,-0.1816694) (0.2441154,-0.1725513) (0.2426818,-0.1635682) (0.2411206,-0.1547127) (0.2394387,-0.1459779)
  (0.2376426,-0.1373574) (0.2357383,-0.1288450) (0.2337317,-0.1204350) (0.2316280,-0.1121220) (0.2294324,-0.1039009)
  (0.2271497,-0.0957669) (0.2247843,-0.0877157) (0.2223405,-0.0797428) (0.2198223,-0.0718444) (0.2172333,-0.0640167)
  (0.2145772,-0.0562561) (0.2118573,-0.0485594) (0.2090767,-0.0409233) (0.2062385,-0.0333449) (0.2033454,-0.0258213)
  (0.2004001,-0.0183499) (0.1974052,-0.0109282) (0.1943630,-0.0035537) (0.1912758,0.0037758) (0.1881458,0.0110624)
  (0.1849749,0.0183083) (0.1817652,0.0255152) (0.1785185,0.0326852) (0.1752366,0.0398199) (0.1719211,0.0469211)
  (0.1685736,0.0539902) (0.1651956,0.0610289) (0.1617886,0.0680386) (0.1583540,0.0750207) (0.1548932,0.0819765)
  (0.1514073,0.0889073) (0.1478976,0.0958143) (0.1443653,0.1026987) (0.1408115,0.1095615) (0.1372373,0.1164040)
  (0.1336437,0.1232270) (0.1300317,0.1300317) (0.1264022,0.1368189) (0.1227563,0.1435896) (0.1190947,0.1503447)
  (0.1154184,0.1570850) (0.1117281,0.1638115) (0.1080248,0.1705248) (0.1043092,0.1772258) (0.1005819,0.1839153)
  (0.0968439,0.1905939) (0.0930958,0.1972624) (0.0893382,0.2039216) (0.0855720,0.2105720) (0.0817977,0.2172143)
  (0.0780159,0.2238493) (0.0742274,0.2304774) (0.0704327,0.2370994) (0.0666325,0.2437158) (0.0628273,0.2503273)
  (0.0590177,0.2569344) (0.0552044,0.2635377) (0.0513877,0.2701377) (0.0475684,0.2767351) (0.0437470,0.2833303)
  (0.0399239,0.2899239) (0.0360998,0.2965164) (0.0322751,0.3031084) (0.0284503,0.3097003) (0.0246261,0.3162927)
  (0.0208027,0.3228861) (0.0169809,0.3294809) (0.0131610,0.3360776) (0.0093435,0.3426768) (0.0055289,0.3492789)
  (0.0017177,0.3558843) (-0.0020897,0.3624936) (-0.0058928,0.3691072) (-0.0096912,0.3757255) (-0.0134844,0.3823490)
  (-0.0172720,0.3889780) (-0.0210536,0.3956131) (-0.0248287,0.4022546) (-0.0285971,0.4089029) (-0.0323584,0.4155583)
  (-0.0361121,0.4222213) (-0.0398579,0.4288921) (-0.0435957,0.4355710) (-0.0473250,0.4422583) (-0.0510456,0.4489544)
  (-0.0547574,0.4556592) (-0.0584602,0.4623731) (-0.0621539,0.4690961) (-0.0658384,0.4758283) (-0.0695137,0.4825696)
  (-0.0731801,0.4893199) (-0.0768375,0.4960792) (-0.0804864,0.5028469) (-0.0841271,0.5096229) (-0.0877602,0.5164064)
  (-0.0913864,0.5231969) (-0.0950066,0.5299934) (-0.0986217,0.5367949) (-0.1022332,0.5436001) (-0.1058425,0.5504075)
  (-0.1094516,0.5572151) (-0.1130625,0.5640209) (-0.1166778,0.5708222) (-0.1203005,0.5776161) (-0.1239341,0.5843993)
  (-0.1275823,0.5911677) (-0.1312499,0.5979168) (-0.1349417,0.6046416) (-0.1386637,0.6113363) (-0.1424222,0.6179945)
  (-0.1462244,0.6246090) (-0.1500781,0.6311719) (-0.1539920,0.6376747) (-0.1579749,0.6441084) (-0.1620364,0.6504636)
  (-0.1661861,0.6567306) (-0.1704332,0.6629001) (-0.1747863,0.6689637) (-0.1792525,0.6749141) (-0.1838366,0.6807467)
  (-0.1885401,0.6864599) (-0.1933601,0.6920565) (-0.1982889,0.6975444) (-0.2033128,0.7029372) (-0.2084133,0.7082534)
  (-0.2135684,0.7135150) (-0.2187562,0.7187438) (-0.2239591,0.7239575) (-0.2291667,0.7291666) (-0.2343750,0.7343750)
  (-0.2395833,0.7395833) (-0.2447917,0.7447917) (-0.2500000,0.7500000)};
\node[infinite end] at (0.00000,-1.00000) {};
\node[finite end] at (-0.25000,0.75000) {};
\atlaslabel{01}{\mathsf I^{0}\,\to\,H_\infty^{-}}{Schwarzschild}
\end{scope}
\begin{scope}[shift={(0.00,0.00)}]
\atlasdiamond
\draw[atlas horizon] (0.75000,-0.25000) -- (-0.25000,0.75000);
\draw[atlas curve] plot coordinates {
  (0.00000,-1.00000) (-0.00054,-0.63013) (-0.00416,-0.43686) (-0.00810,-0.34846) (-0.01343,-0.27016)
  (-0.02031,-0.19776) (-0.02956,-0.12446) (-0.03972,-0.06089) (-0.05173,0.00113) (-0.06740,0.06909)
  (-0.08451,0.13307) (-0.11989,0.24680) (-0.19789,0.47324) (-0.21370,0.52451) (-0.22555,0.56809)
  (-0.23648,0.61670) (-0.24401,0.66214) (-0.24850,0.70621) (-0.25000,0.75000)};
\node[infinite end] at (0.00000,-1.00000) {};
\node[finite end] at (-0.25000,0.75000) {};
\atlaslabel{02}{\mathsf I^{0}\,\to\,H_a^{-}}{Extremals}
\end{scope}
\begin{scope}[shift={(2.66,0.00)}]
\atlasdiamond
\draw[atlas horizon] (0.75000,-0.25000) -- (-0.25000,0.75000);
\draw[atlas curve] plot coordinates {
  (0.00000,-1.00000) (-0.00100,-0.63551) (-0.00332,-0.53622) (-0.00758,-0.44809) (-0.01459,-0.36382)
  (-0.02393,-0.29026) (-0.03749,-0.21494) (-0.05361,-0.14852) (-0.07365,-0.08423) (-0.09725,-0.02332)
  (-0.12366,0.03340) (-0.15545,0.09159) (-0.19146,0.14890) (-0.23626,0.21196) (-0.28183,0.27004)
  (-0.35898,0.36248) (-0.38024,0.39053) (-0.39093,0.40739) (-0.39874,0.42304) (-0.40399,0.43788)
  (-0.40725,0.45339) (-0.40846,0.46824) (-0.40806,0.48354) (-0.40606,0.50009) (-0.40226,0.51837)
  (-0.38994,0.55635) (-0.37204,0.59491) (-0.34936,0.63303) (-0.32178,0.67121) (-0.29043,0.70814)
  (-0.25000,0.75000)};
\node[infinite end] at (0.00000,-1.00000) {};
\node[finite end] at (-0.25000,0.75000) {};
\atlaslabel{03}{\mathsf I^{0}\,\to\,H_0^{-}}{Inertial horizons}
\end{scope}
\begin{scope}[shift={(-2.66,-3.10)}]
\atlasdiamond
\draw[atlas horizon] (0.75000,-0.25000) -- (-0.25000,0.75000);
\draw[atlas curve] plot coordinates {
  (0.00000,-1.00000) (0.05335,-0.94566) (0.09856,-0.89656) (0.14101,-0.84685) (0.17842,-0.79910)
  (0.21005,-0.75437) (0.23607,-0.71248) (0.25703,-0.67244) (0.27293,-0.63410) (0.28485,-0.59430)
  (0.29317,-0.55039) (0.30646,-0.42850) (0.32522,-0.27315) (0.32891,-0.22219) (0.32974,-0.17652)
  (0.32796,-0.13537) (0.32332,-0.09347) (0.31570,-0.05207) (0.30648,-0.01588) (0.29270,0.02637)
  (0.27594,0.06830) (0.25652,0.10972) (0.23110,0.15717) (0.20339,0.20339) (0.17417,0.24810)
  (0.13556,0.30284) (0.09300,0.35933) (0.04475,0.42003) (-0.00833,0.48402) (-0.07409,0.56042)
  (-0.14083,0.63529) (-0.19742,0.69627) (-0.25000,0.75000)};
\node[infinite end] at (0.00000,-1.00000) {};
\node[finite end] at (-0.25000,0.75000) {};
\atlaslabel{04}{\mathsf C^{-}\,\to\,H_\infty^{-}}{Taub--NUT}
\end{scope}
\begin{scope}[shift={(0.00,-3.10)}]
\atlasdiamond
\draw[atlas horizon] (0.75000,-0.25000) -- (-0.25000,0.75000);
\draw[atlas curve] plot coordinates {
  (0.00000,-1.00000) (0.07621,-0.92126) (0.10966,-0.88394) (0.14059,-0.84736) (0.16920,-0.81130)
  (0.19521,-0.77600) (0.21766,-0.74272) (0.23665,-0.71146) (0.25243,-0.68189) (0.26510,-0.65407)
  (0.27495,-0.62756) (0.28234,-0.60153) (0.28745,-0.57463) (0.28986,-0.54858) (0.28974,-0.52184)
  (0.28730,-0.49656) (0.28031,-0.46109) (0.26876,-0.42298) (0.25252,-0.38199) (0.22981,-0.33423)
  (0.18607,-0.25444) (0.05310,-0.03133) (-0.01926,0.09651) (-0.05812,0.16935) (-0.09317,0.23823)
  (-0.12610,0.30660) (-0.15516,0.37123) (-0.17783,0.42595) (-0.19804,0.47997) (-0.21448,0.53007)
  (-0.22716,0.57572) (-0.23716,0.62056) (-0.24431,0.66446) (-0.24858,0.70749) (-0.25000,0.75000)};
\node[infinite end] at (0.00000,-1.00000) {};
\node[finite end] at (-0.25000,0.75000) {};
\atlaslabel{05}{\mathsf C^{-}\,\to\,H_a^{-}}{--}
\end{scope}
\begin{scope}[shift={(2.66,-3.10)}]
\atlasdiamond
\draw[atlas horizon] (0.75000,-0.25000) -- (-0.25000,0.75000);
\draw[atlas curve] plot coordinates {
  (0.00000,-1.00000) (0.07621,-0.92126) (0.10966,-0.88394) (0.14059,-0.84736) (0.16920,-0.81130)
  (0.19521,-0.77600) (0.21766,-0.74272) (0.23665,-0.71146) (0.25243,-0.68189) (0.26509,-0.65407)
  (0.27540,-0.62618) (0.28268,-0.60003) (0.28741,-0.57466) (0.28979,-0.54866) (0.28961,-0.52197)
  (0.28706,-0.49680) (0.28048,-0.46407) (0.27092,-0.43241) (0.25679,-0.39661) (0.23894,-0.35943)
  (0.21792,-0.32141) (0.19031,-0.27674) (0.16014,-0.23203) (0.12314,-0.18087) (0.08568,-0.13191)
  (0.04036,-0.07541) (-0.05659,0.03832) (-0.15153,0.14318) (-0.31653,0.31798) (-0.35623,0.36172)
  (-0.38297,0.39577) (-0.39225,0.41063) (-0.39861,0.42342) (-0.40423,0.43932) (-0.40735,0.45473)
  (-0.40846,0.47099) (-0.40752,0.48921) (-0.40451,0.50844) (-0.39920,0.52963) (-0.39205,0.55088)
  (-0.38285,0.57299) (-0.37234,0.59434) (-0.35987,0.61638) (-0.33004,0.66046) (-0.29466,0.70345)
  (-0.25000,0.75000)};
\node[infinite end] at (0.00000,-1.00000) {};
\node[finite end] at (-0.25000,0.75000) {};
\atlaslabel{06}{\mathsf C^{-}\,\to\,H_0^{-}}{--}
\end{scope}
\begin{scope}[shift={(-2.66,-6.20)}]
\atlasdiamond
\draw[atlas horizon] (0.75000,-0.25000) -- (-0.25000,0.75000);
\draw[atlas curve] plot coordinates {
  (0.0000000,-1.0000000) (-0.0052083,-0.9947917) (-0.0104167,-0.9895833) (-0.0156250,-0.9843750) (-0.0208333,-0.9791666)
  (-0.0260401,-0.9739567) (-0.0312376,-0.9687376) (-0.0364049,-0.9634882) (-0.0415066,-0.9581733) (-0.0464987,-0.9527487)
  (-0.0513362,-0.9471696) (-0.0559800,-0.9413967) (-0.0603993,-0.9353993) (-0.0645730,-0.9291564) (-0.0684884,-0.9226551)
  (-0.0721396,-0.9158896) (-0.0755264,-0.9088598) (-0.0786521,-0.9015687) (-0.0815225,-0.8940225) (-0.0841451,-0.8862285)
  (-0.0865282,-0.8781949) (-0.0886803,-0.8699303) (-0.0906100,-0.8614433) (-0.0923255,-0.8527422) (-0.0938348,-0.8438348)
  (-0.0951452,-0.8347285) (-0.0962636,-0.8254302) (-0.0971964,-0.8159464) (-0.0979497,-0.8062830) (-0.0985288,-0.7964455)
  (-0.0989390,-0.7864390) (-0.0991850,-0.7762683) (-0.0992713,-0.7659379) (-0.0992022,-0.7554522) (-0.0989817,-0.7448151)
  (-0.0986139,-0.7340306) (-0.0981026,-0.7231026) (-0.0974516,-0.7120349) (-0.0966647,-0.7008313) (-0.0957458,-0.6894958)
  (-0.0946988,-0.6780321) (-0.0935278,-0.6664445) (-0.0922369,-0.6547369) (-0.0908305,-0.6429139) (-0.0893131,-0.6309798)
  (-0.0876894,-0.6189394) (-0.0859644,-0.6067977) (-0.0841431,-0.5945598) (-0.0822311,-0.5822311) (-0.0802338,-0.5698171)
  (-0.0781572,-0.5573239) (-0.0760074,-0.5447574) (-0.0737905,-0.5321239) (-0.0715132,-0.5194299) (-0.0691821,-0.5066821)
  (-0.0668039,-0.4938872) (-0.0643857,-0.4810523) (-0.0619344,-0.4681844) (-0.0594573,-0.4552906) (-0.0569614,-0.4423781)
  (-0.0544539,-0.4294539) (-0.0519420,-0.4165254) (-0.0494327,-0.4035994) (-0.0469330,-0.3906830) (-0.0444497,-0.3777830)
  (-0.0419894,-0.3649061) (-0.0395586,-0.3520586) (-0.0371635,-0.3392469) (-0.0348101,-0.3264768) (-0.0325041,-0.3137541)
  (-0.0302508,-0.3010841) (-0.0280552,-0.2884719) (-0.0259222,-0.2759222) (-0.0238561,-0.2634394) (-0.0218610,-0.2510276)
  (-0.0199405,-0.2386905) (-0.0180979,-0.2264313) (-0.0163364,-0.2142530) (-0.0146584,-0.2021584) (-0.0130663,-0.1901496)
  (-0.0115621,-0.1782288) (-0.0101475,-0.1663975) (-0.0088237,-0.1546571) (-0.0075919,-0.1430086) (-0.0064529,-0.1314529)
  (-0.0054071,-0.1199904) (-0.0044549,-0.1086216) (-0.0035963,-0.0973463) (-0.0028312,-0.0861645) (-0.0021591,-0.0750758)
  (-0.0015797,-0.0640797) (-0.0010922,-0.0531756) (-0.0006958,-0.0423625) (-0.0003895,-0.0316395) (-0.0001723,-0.0210056)
  (-0.0000428,-0.0104595) (0.0000000,0.0000000) (-0.0000424,0.0103743) (-0.0001685,0.0206648) (-0.0003770,0.0308730)
  (-0.0006663,0.0410004) (-0.0010347,0.0510486) (-0.0014807,0.0610193) (-0.0020028,0.0709139) (-0.0025991,0.0807342)
  (-0.0032681,0.0904819) (-0.0040081,0.1001585) (-0.0048175,0.1097658) (-0.0056946,0.1193054) (-0.0066378,0.1287789)
  (-0.0076454,0.1381879) (-0.0087158,0.1475342) (-0.0098475,0.1568192) (-0.0110388,0.1660445) (-0.0122883,0.1752117)
  (-0.0135944,0.1843223) (-0.0149556,0.1933777) (-0.0163704,0.2023796) (-0.0178376,0.2113291) (-0.0193555,0.2202278)
  (-0.0209230,0.2290770) (-0.0225386,0.2378780) (-0.0242012,0.2466322) (-0.0259094,0.2553406) (-0.0276620,0.2640047)
  (-0.0294579,0.2726254) (-0.0312960,0.2812040) (-0.0331751,0.2897415) (-0.0350943,0.2982391) (-0.0370525,0.3066975)
  (-0.0390487,0.3151180) (-0.0410821,0.3235012) (-0.0431517,0.3318483) (-0.0452569,0.3401598) (-0.0473966,0.3484367)
  (-0.0495704,0.3566796) (-0.0517774,0.3648893) (-0.0540170,0.3730663) (-0.0562887,0.3812113) (-0.0585920,0.3893247)
  (-0.0609263,0.3974070) (-0.0632913,0.4054587) (-0.0656868,0.4134799) (-0.0681123,0.4214711) (-0.0705677,0.4294323)
  (-0.0730528,0.4373638) (-0.0755678,0.4452656) (-0.0781125,0.4531375) (-0.0806871,0.4609795) (-0.0832919,0.4687914)
  (-0.0859272,0.4765728) (-0.0885935,0.4843232) (-0.0912913,0.4920420) (-0.0940213,0.4997287) (-0.0967845,0.5073822)
  (-0.0995817,0.5150016) (-0.1024142,0.5225858) (-0.1052834,0.5301333) (-0.1081907,0.5376426) (-0.1111381,0.5451119)
  (-0.1141274,0.5525393) (-0.1171610,0.5599224) (-0.1202413,0.5672587) (-0.1233714,0.5745453) (-0.1265542,0.5817791)
  (-0.1297934,0.5889566) (-0.1330929,0.5960738) (-0.1364568,0.6031265) (-0.1398899,0.6101101) (-0.1433973,0.6170194)
  (-0.1469843,0.6238490) (-0.1506569,0.6305931) (-0.1544213,0.6372454) (-0.1582837,0.6437996) (-0.1622507,0.6502493)
  (-0.1663287,0.6565880) (-0.1705234,0.6628099) (-0.1748401,0.6689099) (-0.1792823,0.6748844) (-0.1838517,0.6807317)
  (-0.1885469,0.6864531) (-0.1933628,0.6920538) (-0.1982898,0.6975435) (-0.2033131,0.7029369) (-0.2084133,0.7082533)
  (-0.2135684,0.7135150) (-0.2187562,0.7187438) (-0.2239591,0.7239575) (-0.2291667,0.7291666) (-0.2343750,0.7343750)
  (-0.2395833,0.7395833) (-0.2447917,0.7447917) (-0.2500000,0.7500000)};
\node[infinite end] at (0.00000,-1.00000) {};
\node[finite end] at (-0.25000,0.75000) {};
\atlaslabel{07}{\mathsf C^{+}\,\to\,H_\infty^{-}}{Carlitz--Willey}
\end{scope}
\begin{scope}[shift={(0.00,-6.20)}]
\atlasdiamond
\draw[atlas horizon] (0.75000,-0.25000) -- (-0.25000,0.75000);
\draw[atlas curve] plot coordinates {
  (0.00000,-1.00000) (-0.06350,-0.93493) (-0.11710,-0.87534) (-0.16572,-0.81582) (-0.20657,-0.75955)
  (-0.23843,-0.70832) (-0.26190,-0.66158) (-0.27069,-0.63977) (-0.27803,-0.61770) (-0.28367,-0.59578)
  (-0.28749,-0.57459) (-0.29014,-0.54299) (-0.28921,-0.51144) (-0.28458,-0.47795) (-0.27602,-0.44219)
  (-0.26465,-0.40707) (-0.24891,-0.36677) (-0.17046,-0.19404) (-0.15388,-0.15424) (-0.13838,-0.11239)
  (-0.12492,-0.06885) (-0.11440,-0.02405) (-0.10754,0.02159) (-0.10484,0.06107) (-0.10486,0.09398)
  (-0.10743,0.13323) (-0.11245,0.17189) (-0.11942,0.20958) (-0.12929,0.25185) (-0.14342,0.30279)
  (-0.20415,0.49217) (-0.22785,0.57731) (-0.23768,0.62296) (-0.24461,0.66669) (-0.24866,0.70864)
  (-0.25000,0.75000)};
\node[infinite end] at (0.00000,-1.00000) {};
\node[finite end] at (-0.25000,0.75000) {};
\atlaslabel{08}{\mathsf C^{+}\,\to\,H_a^{-}}{Schwarzschild--M\"obius}
\end{scope}
\begin{scope}[shift={(2.66,-6.20)}]
\atlasdiamond
\draw[atlas horizon] (0.75000,-0.25000) -- (-0.25000,0.75000);
\draw[atlas curve] plot coordinates {
  (0.00000,-1.00000) (-0.06350,-0.93493) (-0.11710,-0.87534) (-0.16572,-0.81582) (-0.20657,-0.75955)
  (-0.23843,-0.70832) (-0.26190,-0.66158) (-0.27069,-0.63977) (-0.27804,-0.61770) (-0.28367,-0.59578)
  (-0.28749,-0.57459) (-0.29002,-0.54670) (-0.28968,-0.51767) (-0.28627,-0.48735) (-0.27970,-0.45563)
  (-0.26912,-0.41952) (-0.25517,-0.38134) (-0.18561,-0.22129) (-0.16956,-0.18022) (-0.15842,-0.14697)
  (-0.14873,-0.11034) (-0.14221,-0.07198) (-0.14005,-0.03364) (-0.14205,-0.00101) (-0.14762,0.03122)
  (-0.15837,0.06811) (-0.17302,0.10394) (-0.19064,0.13836) (-0.21883,0.18435) (-0.25092,0.22970)
  (-0.28931,0.27873) (-0.36221,0.36646) (-0.38553,0.39843) (-0.39624,0.41748) (-0.40362,0.43657)
  (-0.40758,0.45592) (-0.40843,0.47659) (-0.40472,0.50741) (-0.39587,0.54018) (-0.38223,0.57434)
  (-0.36394,0.60950) (-0.34191,0.64403) (-0.31596,0.67849) (-0.28661,0.71230) (-0.25000,0.75000)};
\node[infinite end] at (0.00000,-1.00000) {};
\node[finite end] at (-0.25000,0.75000) {};
\atlaslabel{09}{\mathsf C^{+}\,\to\,H_0^{-}}{--}
\end{scope}
\end{tikzpicture}
\caption{One-horizon classes 01--09 of Table~\ref{tab:classes}. Names identify published examples with the indicated endpoints. A dash marks a class without a verified example. All mirrors end moving left. Schwarzschild (01) and Carlitz--Willey (07) are drawn from their exact ray maps~\cite{Cong2019} with a common future horizon and exponential scale. The other curves illustrate the endpoint classes. The upper, middle, and lower rows start at rest, at leftward light speed, and at rightward light speed, respectively. Each curve runs from an open dot at past timelike infinity to a filled dot on the dashed horizon. From left to right the limiting \(|\alpha|\) decreases from infinite (\(H_\infty\)) through finite nonzero (\(H_a\)) to zero (\(H_0\)). Using the compactification \(U=\arctan u\), \(V=\arctan v\), the \(H_\infty\) curve is tangent to its horizon, the \(H_0\) curve is tangent to the diamond edge, and the \(H_a\) tangent lies between them. Time increases upward and space to the right. Endpoint signs give the velocity in Minkowski coordinates. Under the compactification the apparent direction of a curve near its endpoint can change. }
\label{fig:one-horizon}
\end{figure}
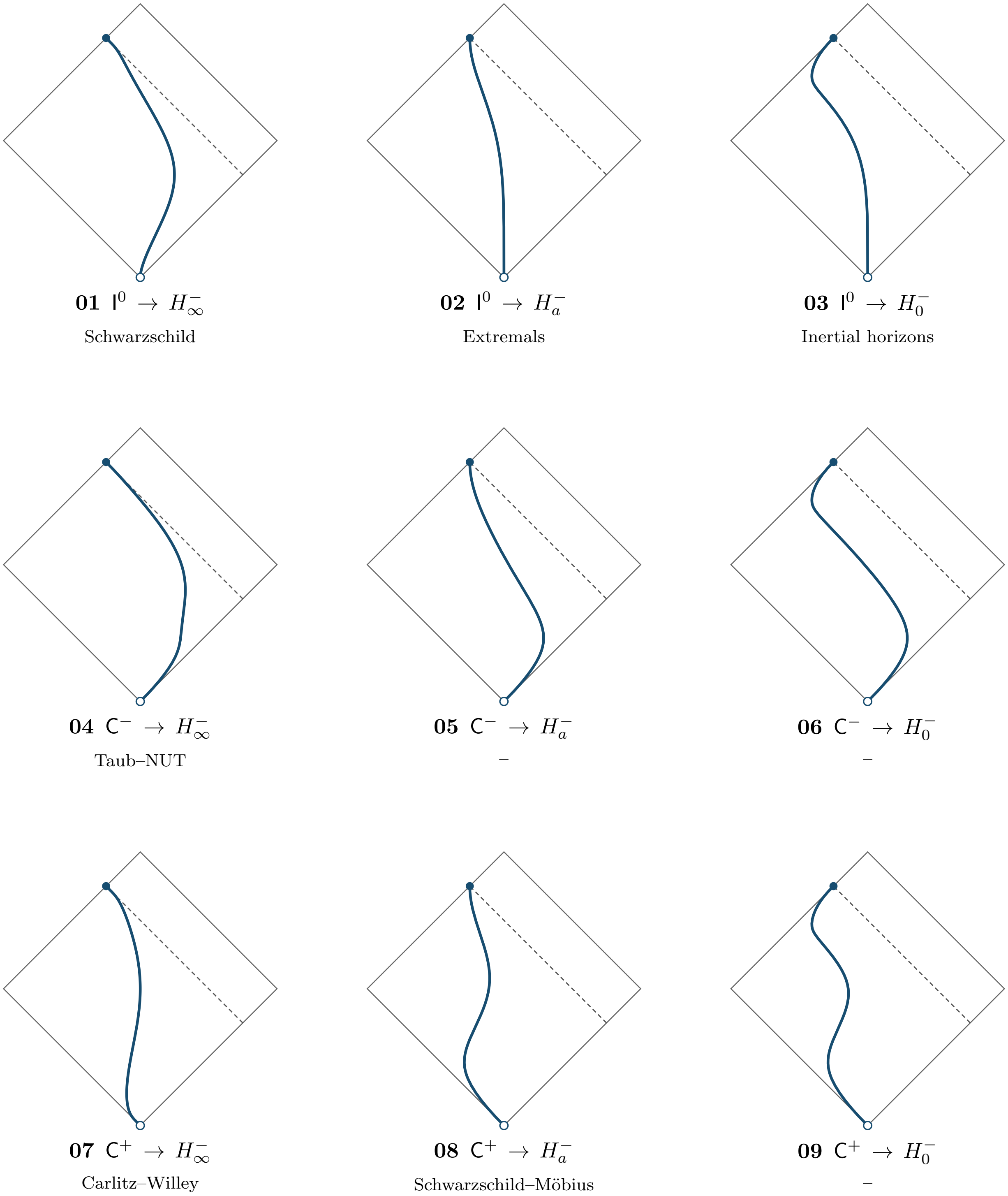
\clearpage
\begin{figure}[!ht]
\centering
\begin{tikzpicture}[x=1.83cm,y=1.83cm]
\node[font=\large\bfseries] at (0,1.42) {Two horizons};
\begin{scope}[shift={(-3.06,0.00)}]
\atlasdiamond
\draw[atlas horizon] (0.25000,-0.75000) -- (-0.75000,0.25000);
\draw[atlas horizon] (0.75000,-0.25000) -- (-0.25000,0.75000);
\draw[atlas curve] plot coordinates {
  (0.25000,-0.75000) (0.19831,-0.69641) (0.18143,-0.67628) (0.16793,-0.65774) (0.15487,-0.63639)
  (0.14431,-0.61525) (0.13438,-0.59053) (0.12633,-0.56541) (0.11850,-0.53491) (0.11174,-0.50261)
  (0.08282,-0.33397) (0.06370,-0.24031) (0.03659,-0.13069) (-0.03004,0.10645) (-0.05661,0.20972)
  (-0.08025,0.32022) (-0.11342,0.51117) (-0.12195,0.54918) (-0.13168,0.58270) (-0.13981,0.60474)
  (-0.14877,0.62470) (-0.15910,0.64378) (-0.17170,0.66322) (-0.18523,0.68104) (-0.20110,0.69953)
  (-0.25000,0.75000)};
\node[finite end] at (0.25000,-0.75000) {};
\node[finite end] at (-0.25000,0.75000) {};
\atlaslabel{10}{H_\infty^{-}\,\to\,H_\infty^{-}}{de Sitter}
\end{scope}
\begin{scope}[shift={(0.00,0.00)}]
\atlasdiamond
\draw[atlas horizon] (0.25000,-0.75000) -- (-0.75000,0.25000);
\draw[atlas horizon] (0.75000,-0.25000) -- (-0.25000,0.75000);
\draw[atlas curve] plot coordinates {
  (0.25000,-0.75000) (0.24756,-0.69386) (0.23582,-0.58196) (0.23456,-0.54930) (0.23501,-0.51869)
  (0.23720,-0.48426) (0.24120,-0.44655) (0.26120,-0.30879) (0.26832,-0.25146) (0.27286,-0.19419)
  (0.27394,-0.14285) (0.27120,-0.08680) (0.26391,-0.03081) (0.25393,0.01664) (0.23818,0.07090)
  (0.22449,0.10873) (0.20905,0.14564) (0.19212,0.18154) (0.17401,0.21632) (0.13141,0.28847)
  (0.10347,0.33094) (0.07576,0.37047) (0.00622,0.46204) (-0.07692,0.56243) (-0.16725,0.66404)
  (-0.25000,0.75000)};
\node[finite end] at (0.25000,-0.75000) {};
\node[finite end] at (-0.25000,0.75000) {};
\atlaslabel{12}{H_a^{-}\,\to\,H_\infty^{-}}{Schwarzschild--M\"obius (two horizons)}
\end{scope}
\begin{scope}[shift={(3.06,0.00)}]
\atlasdiamond
\draw[atlas horizon] (0.25000,-0.75000) -- (-0.75000,0.25000);
\draw[atlas horizon] (0.75000,-0.25000) -- (-0.25000,0.75000);
\draw[atlas curve] plot coordinates {
  (0.25000,-0.75000) (0.28542,-0.71358) (0.31242,-0.68281) (0.33707,-0.65088) (0.35844,-0.61873)
  (0.37665,-0.58597) (0.39088,-0.55400) (0.40144,-0.52204) (0.40775,-0.49192) (0.40998,-0.46672)
  (0.40915,-0.44090) (0.39235,-0.33257) (0.38328,-0.21508) (0.37888,-0.17300) (0.37381,-0.13926)
  (0.36804,-0.11001) (0.36060,-0.07990) (0.35135,-0.04913) (0.33771,-0.01152) (0.32424,0.02022)
  (0.30566,0.05862) (0.28471,0.09714) (0.26172,0.13557) (0.23287,0.18000) (0.17121,0.26611)
  (0.13084,0.31840) (0.08300,0.37771) (-0.02630,0.50660) (-0.15463,0.65047) (-0.20350,0.70265)
  (-0.25000,0.75000)};
\node[finite end] at (0.25000,-0.75000) {};
\node[finite end] at (-0.25000,0.75000) {};
\atlaslabel{14}{H_0^{-}\,\to\,H_\infty^{-}}{--}
\end{scope}
\begin{scope}[shift={(-3.06,-2.78)}]
\atlasdiamond
\draw[atlas horizon] (-0.25000,-0.75000) -- (0.75000,0.25000);
\draw[atlas horizon] (0.75000,-0.25000) -- (-0.25000,0.75000);
\draw[atlas curve] plot coordinates {
  (-0.25000,-0.75000) (-0.20306,-0.70217) (-0.15608,-0.65177) (0.00584,-0.46947) (0.12316,-0.33329)
  (0.17094,-0.27506) (0.20496,-0.23142) (0.23514,-0.19002) (0.25633,-0.15829) (0.27445,-0.12800)
  (0.28927,-0.09916) (0.30064,-0.07159) (0.30852,-0.04505) (0.31290,-0.01918) (0.31388,-0.00000)
  (0.31290,0.01918) (0.30852,0.04505) (0.30064,0.07159) (0.28927,0.09916) (0.27445,0.12800)
  (0.25633,0.15829) (0.23514,0.19002) (0.20496,0.23142) (0.17094,0.27506) (0.12316,0.33329)
  (0.00584,0.46947) (-0.15608,0.65177) (-0.20306,0.70217) (-0.25000,0.75000)};
\node[finite end] at (-0.25000,-0.75000) {};
\node[finite end] at (-0.25000,0.75000) {};
\atlaslabel{11}{H_\infty^{+}\,\to\,H_\infty^{-}}{Davies--Fulling}
\end{scope}
\begin{scope}[shift={(0.00,-2.78)}]
\atlasdiamond
\draw[atlas horizon] (-0.25000,-0.75000) -- (0.75000,0.25000);
\draw[atlas horizon] (0.75000,-0.25000) -- (-0.25000,0.75000);
\draw[atlas curve] plot coordinates {
  (-0.25000,-0.75000) (-0.24924,-0.71877) (-0.24694,-0.68739) (-0.24309,-0.65558) (-0.23779,-0.62405)
  (-0.23123,-0.59349) (-0.22315,-0.56282) (-0.21385,-0.53326) (-0.20247,-0.50229) (-0.17821,-0.44686)
  (-0.14379,-0.38023) (-0.10517,-0.31270) (0.00679,-0.12441) (0.03901,-0.06547) (0.06267,-0.01756)
  (0.08570,0.03713) (0.10202,0.08810) (0.10760,0.11215) (0.11151,0.13529) (0.11382,0.15759)
  (0.11461,0.17911) (0.11346,0.20670) (0.11004,0.23316) (0.10461,0.25862) (0.09541,0.28918)
  (0.08404,0.31842) (0.06894,0.35048) (0.05090,0.38339) (0.03276,0.41302) (0.00838,0.44940)
  (-0.02093,0.48972) (-0.05281,0.53078) (-0.08862,0.57447) (-0.16904,0.66589) (-0.25000,0.75000)};
\node[finite end] at (-0.25000,-0.75000) {};
\node[finite end] at (-0.25000,0.75000) {};
\atlaslabel{13}{H_a^{+}\,\to\,H_\infty^{-}}{KRW (iii)}
\end{scope}
\begin{scope}[shift={(3.06,-2.78)}]
\atlasdiamond
\draw[atlas horizon] (-0.25000,-0.75000) -- (0.75000,0.25000);
\draw[atlas horizon] (0.75000,-0.25000) -- (-0.25000,0.75000);
\draw[atlas curve] plot coordinates {
  (-0.25000,-0.75000) (-0.29320,-0.70508) (-0.32726,-0.66414) (-0.35646,-0.62194) (-0.37944,-0.58028)
  (-0.38872,-0.55939) (-0.39644,-0.53847) (-0.40226,-0.51837) (-0.40622,-0.49902) (-0.40818,-0.48121)
  (-0.40825,-0.46452) (-0.40626,-0.44814) (-0.40247,-0.43358) (-0.39622,-0.41821) (-0.38795,-0.40318)
  (-0.37672,-0.38652) (-0.36015,-0.36518) (-0.32240,-0.32122) (-0.17970,-0.16125) (-0.11192,-0.08291)
  (-0.04948,-0.00691) (-0.00012,0.05887) (0.02075,0.08983) (0.03860,0.11921) (0.05330,0.14698)
  (0.06224,0.16680) (0.06944,0.18584) (0.07640,0.21013) (0.08052,0.23336) (0.08202,0.25571)
  (0.08112,0.27736) (0.07807,0.29843) (0.07313,0.31899) (0.06470,0.34406) (0.05424,0.36843)
  (0.04226,0.39204) (0.02620,0.41979) (0.00726,0.44919) (-0.04137,0.51595) (-0.10394,0.59250)
  (-0.17631,0.67376) (-0.25000,0.75000)};
\node[finite end] at (-0.25000,-0.75000) {};
\node[finite end] at (-0.25000,0.75000) {};
\atlaslabel{15}{H_0^{+}\,\to\,H_\infty^{-}}{KRW (\(a=3/4\))}
\end{scope}
\begin{scope}[shift={(-3.06,-5.56)}]
\atlasdiamond
\draw[atlas horizon] (0.25000,-0.75000) -- (-0.75000,0.25000);
\draw[atlas horizon] (0.75000,-0.25000) -- (-0.25000,0.75000);
\draw[atlas curve] plot coordinates {
  (0.25000,-0.75000) (0.24906,-0.71536) (0.24625,-0.68063) (0.24144,-0.64470) (0.23481,-0.60874)
  (0.22634,-0.57199) (0.21544,-0.53221) (0.20210,-0.48964) (0.18605,-0.44354) (0.15744,-0.36895)
  (0.12063,-0.27985) (-0.13475,0.31347) (-0.17299,0.40861) (-0.20110,0.48665) (-0.22283,0.55849)
  (-0.23810,0.62539) (-0.24334,0.65729) (-0.24704,0.68844) (-0.24926,0.71927) (-0.25000,0.75000)};
\node[finite end] at (0.25000,-0.75000) {};
\node[finite end] at (-0.25000,0.75000) {};
\atlaslabel{16}{H_a^{-}\,\to\,H_a^{-}}{anti-de Sitter}
\end{scope}
\begin{scope}[shift={(0.00,-5.56)}]
\atlasdiamond
\draw[atlas horizon] (0.25000,-0.75000) -- (-0.75000,0.25000);
\draw[atlas horizon] (0.75000,-0.25000) -- (-0.25000,0.75000);
\draw[atlas curve] plot coordinates {
  (0.25000,-0.75000) (0.29320,-0.70508) (0.32726,-0.66414) (0.35646,-0.62194) (0.37944,-0.58028)
  (0.38903,-0.55863) (0.39672,-0.53761) (0.40250,-0.51741) (0.40639,-0.49797) (0.40826,-0.48010)
  (0.40822,-0.46340) (0.40611,-0.44707) (0.40226,-0.43265) (0.39674,-0.41901) (0.38899,-0.40466)
  (0.36585,-0.37236) (0.20016,-0.18362) (0.14722,-0.11912) (0.09528,-0.05152) (0.05169,0.00938)
  (0.00940,0.07281) (-0.03418,0.14327) (-0.07348,0.21185) (-0.11605,0.29263) (-0.15196,0.36782)
  (-0.18314,0.44145) (-0.20795,0.51000) (-0.22665,0.57396) (-0.23971,0.63448) (-0.24745,0.69294)
  (-0.25000,0.75000)};
\node[finite end] at (0.25000,-0.75000) {};
\node[finite end] at (-0.25000,0.75000) {};
\atlaslabel{18}{H_0^{-}\,\to\,H_a^{-}}{--}
\end{scope}
\begin{scope}[shift={(3.06,-5.56)}]
\atlasdiamond
\draw[atlas horizon] (0.25000,-0.75000) -- (-0.75000,0.25000);
\draw[atlas horizon] (0.75000,-0.25000) -- (-0.25000,0.75000);
\draw[atlas curve] plot coordinates {
  (0.25000,-0.75000) (0.29700,-0.70082) (0.33337,-0.65597) (0.34936,-0.63303) (0.36379,-0.60975)
  (0.37634,-0.58659) (0.38688,-0.56382) (0.39558,-0.54103) (0.40226,-0.51838) (0.40654,-0.49690)
  (0.40835,-0.47779) (0.40790,-0.45973) (0.40521,-0.44326) (0.40019,-0.42738) (0.39298,-0.41212)
  (0.38070,-0.39277) (0.36233,-0.36934) (0.33580,-0.33958) (0.29823,-0.30014) (-0.22376,0.22445)
  (-0.32738,0.33057) (-0.35922,0.36569) (-0.37958,0.39120) (-0.39375,0.41354) (-0.40262,0.43408)
  (-0.40631,0.44840) (-0.40826,0.46465) (-0.40818,0.48127) (-0.40621,0.49904) (-0.40226,0.51838)
  (-0.39643,0.53847) (-0.38872,0.55939) (-0.37913,0.58093) (-0.35618,0.62239) (-0.32705,0.66441)
  (-0.29320,0.70508) (-0.25000,0.75000)};
\node[finite end] at (0.25000,-0.75000) {};
\node[finite end] at (-0.25000,0.75000) {};
\atlaslabel{20}{H_0^{-}\,\to\,H_0^{-}}{--}
\end{scope}
\begin{scope}[shift={(-3.06,-8.34)}]
\draw[focus frame] (-1.32,-1.67) rectangle (1.32,1.12);
\atlasdiamond
\draw[atlas horizon] (-0.25000,-0.75000) -- (0.75000,0.25000);
\draw[atlas horizon] (0.75000,-0.25000) -- (-0.25000,0.75000);
\draw[atlas curve] plot coordinates {
  (-0.25000,-0.75000) (-0.24347,-0.72632) (-0.23997,-0.70387) (-0.23922,-0.68358) (-0.24084,-0.66289)
  (-0.24492,-0.64159) (-0.25227,-0.61742) (-0.26148,-0.59462) (-0.27388,-0.56930) (-0.30333,-0.51939)
  (-0.34571,-0.45775) (-0.39570,-0.39106) (-0.53923,-0.20634) (-0.56924,-0.16538) (-0.59426,-0.12870)
  (-0.61957,-0.08610) (-0.63270,-0.05804) (-0.63879,-0.04070) (-0.64281,-0.02411) (-0.64506,0.00000)
  (-0.64281,0.02411) (-0.63879,0.04070) (-0.63270,0.05804) (-0.61957,0.08610) (-0.59426,0.12870)
  (-0.56924,0.16538) (-0.53923,0.20634) (-0.39570,0.39106) (-0.34571,0.45775) (-0.30333,0.51939)
  (-0.27388,0.56930) (-0.26148,0.59462) (-0.25227,0.61742) (-0.24492,0.64159) (-0.24084,0.66289)
  (-0.23922,0.68358) (-0.23997,0.70387) (-0.24347,0.72632) (-0.25000,0.75000)};
\node[finite end] at (-0.25000,-0.75000) {};
\node[finite end] at (-0.25000,0.75000) {};
\atlaslabel{17}{H_a^{+}\,\to\,H_a^{-}\enspace\text{\footnotesize This paper.}}{Quantum energy cancellation}
\end{scope}
\begin{scope}[shift={(0.00,-8.34)}]
\atlasdiamond
\draw[atlas horizon] (-0.25000,-0.75000) -- (0.75000,0.25000);
\draw[atlas horizon] (0.75000,-0.25000) -- (-0.25000,0.75000);
\draw[atlas curve] plot coordinates {
  (-0.25000,-0.75000) (-0.28784,-0.71097) (-0.31723,-0.67692) (-0.34347,-0.64177) (-0.36571,-0.60641)
  (-0.38410,-0.57023) (-0.39753,-0.53510) (-0.40570,-0.50221) (-0.40850,-0.47185) (-0.40706,-0.45213)
  (-0.40236,-0.43257) (-0.39484,-0.41464) (-0.38349,-0.39532) (-0.36063,-0.36451) (-0.28588,-0.27471)
  (-0.24297,-0.21974) (-0.20578,-0.16663) (-0.17539,-0.11640) (-0.15341,-0.07280) (-0.13514,-0.02674)
  (-0.12319,0.01514) (-0.11560,0.05809) (-0.11270,0.09541) (-0.11298,0.13288) (-0.11686,0.17630)
  (-0.12381,0.21882) (-0.13307,0.26052) (-0.14625,0.30941) (-0.20598,0.49803) (-0.22869,0.58082)
  (-0.23813,0.62537) (-0.24480,0.66815) (-0.24870,0.70930) (-0.25000,0.75000)};
\node[finite end] at (-0.25000,-0.75000) {};
\node[finite end] at (-0.25000,0.75000) {};
\atlaslabel{19}{H_0^{+}\,\to\,H_a^{-}}{Airy--M\"obius}
\end{scope}
\begin{scope}[shift={(3.06,-8.34)}]
\atlasdiamond
\draw[atlas horizon] (-0.25000,-0.75000) -- (0.75000,0.25000);
\draw[atlas horizon] (0.75000,-0.25000) -- (-0.25000,0.75000);
\draw[atlas curve] plot coordinates {
  (-0.25000,-0.75000) (-0.28784,-0.71097) (-0.31723,-0.67692) (-0.34347,-0.64177) (-0.36571,-0.60641)
  (-0.38410,-0.57023) (-0.39753,-0.53510) (-0.40570,-0.50221) (-0.40850,-0.47185) (-0.40707,-0.45213)
  (-0.40280,-0.43391) (-0.39556,-0.41607) (-0.38454,-0.39690) (-0.36075,-0.36462) (-0.29223,-0.28223)
  (-0.25750,-0.23816) (-0.22633,-0.19469) (-0.20159,-0.15535) (-0.18369,-0.12169) (-0.16984,-0.08923)
  (-0.16059,-0.05977) (-0.15480,-0.02996) (-0.15305,-0.00999) (-0.15305,0.00999) (-0.15480,0.02996)
  (-0.15825,0.04986) (-0.16331,0.06964) (-0.16984,0.08923) (-0.17766,0.10858) (-0.18897,0.13229)
  (-0.21546,0.17813) (-0.25047,0.22877) (-0.28970,0.27912) (-0.36075,0.36462) (-0.38249,0.39378)
  (-0.39259,0.41035) (-0.39989,0.42581) (-0.40471,0.44052) (-0.40756,0.45576) (-0.40850,0.47065)
  (-0.40787,0.48582) (-0.40570,0.50221) (-0.40178,0.52030) (-0.38933,0.55788) (-0.37120,0.59648)
  (-0.34856,0.63423) (-0.32100,0.67220) (-0.29043,0.70814) (-0.25000,0.75000)};
\node[finite end] at (-0.25000,-0.75000) {};
\node[finite end] at (-0.25000,0.75000) {};
\atlaslabel{21}{H_0^{+}\,\to\,H_0^{-}}{--}
\end{scope}
\end{tikzpicture}
\caption{Two-horizon classes 10--21 of Table~\ref{tab:classes}, with the same compactification and labeling as Fig.~\ref{fig:one-horizon}. Classes 10--15 end at \(H_\infty\), 16--19 at \(H_a\), and 20--21 at \(H_0\). Note the ordering involves vertical pairs, with each vertical pair having the same endpoint types. For unequal types, time runs from smaller to larger limiting \(|\alpha|\). The upper member moves left at both ends and has parallel horizons. The lower member moves right in the past and left in the future, and its horizons intersect. Filled dots mark the past and future horizon endpoints of each solid worldline. Boxed panel 17 shows the trajectory of Eq.~\eqref{eq:tanh}, translated in space. The other curves illustrate the endpoint classes.}
\label{fig:two-horizons}
\end{figure}
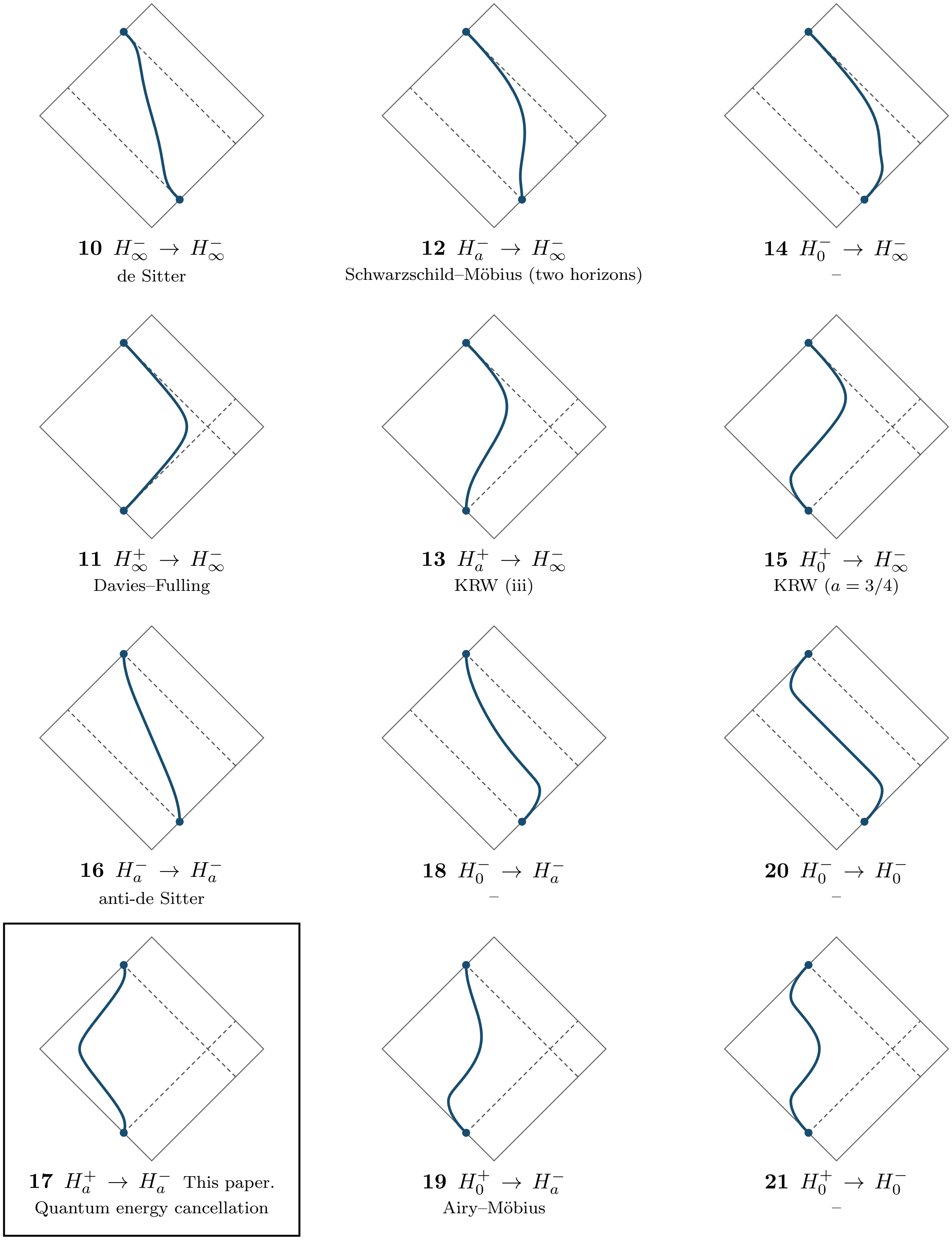
\clearpage

\twocolumngrid
\begingroup
\section{Cosmological correspondence}
\label{sec:cosmological-correspondence}

Cosmologies can also have horizons, and possess a mirror correspondence. Can we have a cosmology with no net energy production despite the appearance of matter in certain phases of its history? This is connected to the concept of cosmic genesis~\cite{GalileanGenesis,SubluminalGenesis,InflationMinkowski,GeneralizedGenesis,HorndeskiGenesis} and to the proposal that a universe can arise as a zero-energy quantum fluctuation of the vacuum~\cite{Tryon}. 

Consider the mirror energy cancellation conditions as constraints on cosmic expansion. For an increasing ray map \(u=f(v)\), identify cosmic time \(T=v\) and scale factor \(a(T)=f(T)>0\) in the spatially flat FLRW metric \(\dd s^2=-\dd T^2+a^2(T)\dd\boldsymbol{x}^{\,2}\). Dots in this section denote \(T\)-derivatives. The quantity governing the correspondence is 
the Schwarzian 
\begin{equation}
 G\equiv\{a,T\}
 =\frac{\dddot a}{\dot a}-\frac32\left(\frac{\ddot a}{\dot a}\right)^2
 =H^2\left(j-\frac32q^2\right),
 \label{eq:cosmo-schwarzian}
\end{equation}
where \(H=\dot a/a\), \(q=-a\ddot a/\dot a^2\), and \(j=a^2\dddot a/\dot a^3\) are the Hubble, deceleration, and jerk parameters. The mirror energies become
\begin{equation}
 E_L=-\frac1{24\pi}\int G\,\dd T,\qquad
 E_R=\frac1{24\pi}\int\frac{G}{\dot a}\,\dd T.
 \label{eq:cosmo-energies}
\end{equation}
All integrals cover the full history corresponding to the reflected rays. Thus cancellation on both sides requires epochs with \(j>3q^2/2\) and \(j<3q^2/2\) to compensate under both weights, \(1\) and \(1/\dot a\).

Recall that in Ref.~\cite{CosmicAcceleration} a cosmological sum rule was derived using a similar integral: 
by multiplying \(G\) by \(1/\sqrt{\dot a}\)  this makes the integrand a total derivative, giving
\begin{equation}
 \int\frac{G}{\sqrt{\dot a}}\,\dd T
 =\left[\frac{\ddot a}{\dot a^{3/2}}\right]_{i}^{f}
 =-2(\alpha_f-\alpha_i).
 \label{eq:cosmo-boundary}
\end{equation}
Here \(i,f\) denote the initial and final endpoints, and \(\alpha=-\ddot a/(2\dot a^{3/2})\) is the original mirror's signed proper acceleration. Equal endpoint accelerations make this particular integral vanish, and Ref.~\cite{CosmicAcceleration} showed that, under the cosmic-genesis assumptions made there, such a cosmology must have some intermediate epoch of cosmic acceleration ($\ddot a>0$). 
However it did not by itself enforce either energy condition in Eq.~\eqref{eq:cosmo-energies}. 

The mirror in Eq.~\eqref{eq:tanh} does have \(E_L=E_R=0\) and \(\alpha_i=\alpha_f=-1\). Its associated expansion history therefore satisfies all three integral constraints, with \(G\not\equiv0\). These are exact cosmographic identities. Thus such a cosmology does have a claim to be a complete zero energy universe, potentially a vacuum fluctuation. 

We note that the Milne expansion law \(a\propto T\) obeys $j=(3/2)q^2$ and satisfies all conditions trivially. However we can deform this expansion law to 
\begin{equation} 
a(T)=\frac{\sinh T-\sinh T_0}{\sinh T_1-\sinh T}\ , 
\end{equation} 
which has a Milne-like scale factor close to $T_0$, and has a finite life from genesis at $T_0$ to a Big Rip pole at $T_1$. This cosmology satisfies both zero-energy conditions in Eq.~\eqref{eq:cosmo-energies} for the particular values $T_0\approx -3.78$, $T_1\approx 2.14$. 
Another deformation is $T(1/r)=-a(r)$, with zero energy for a rather complicated form of $a(r)$, which however has the linear limit $a(r\ll1)\approx r$. Such a cosmology always accelerates, and runs from $T=-\infty$ to a Big Rip at $T=0$. 
\par
\endgroup

%%%%%%%%%%%%%%%%%%% 
\section{Conclusion} \label{sec:concl}

\begingroup
We classified smooth timelike mirror trajectories according to their past and future horizon structure. Of the nine one-horizon and twelve two-horizon classes, only one admits nonzero, absolutely integrable flux whose integral, i.e.\ energy, vanishes separately on each side. The zero quantum energy solutions we construct in this class have three features.
\begin{points}
 \item Two opposing horizons
 \item Asymptotically uniform acceleration
 \item One tuned pulse amplitude
\end{points}

The first two features identify the allowed geometry. Cancellation requires a finite endpoint in each outgoing null coordinate and hence opposite limiting velocities. The signed proper acceleration approaches a finite, nonzero constant at each horizon. The two limits have the same sign and may differ in magnitude. For each pulse shape in the family of Sec.~\ref{sec:cancel} at fixed limiting acceleration, both energies vanish at a unique nonzero amplitude \(A_\star\). They are negative for \(0<A<A_\star\) and positive for \(A>A_\star\), all within the same endpoint class.

Through the cosmological correspondence, the two mirror energies become two integrals over the expansion history. The Schwarzian \(G=H^2(j-\tfrac32 q^2)\) of the scale factor must integrate to zero over cosmic time, both with unit weight and with weight \(1/\dot a\). We found expanding histories in which epochs of positive and negative \(G\) satisfy both balances. For the history mapped from our cancelling mirror, equal endpoint accelerations also enforce the cosmological sum rule, and this history has an epoch of cosmic acceleration ($\ddot a>0$). The open question for cosmic genesis is whether these vanishing integrals can be related to the total energy of a universe arising as a zero-energy vacuum fluctuation.
\par
\endgroup

\begin{acknowledgments}
M.G. receives partial support from the FY2024-SGP-1-STMM Faculty Development Competitive Research Grant (FDCRGP) No.~201223FD8824 and SSH20224004 at Nazarbayev University in Qazaqstan.

\end{acknowledgments}

\end{document}